\documentclass[journal]{IEEEtran}

\usepackage{amsmath}
\usepackage{amssymb}
\usepackage{amsthm}
\usepackage{graphicx}
\usepackage{color}
\usepackage{algorithm}
\usepackage{algorithmic}
\usepackage{enumerate}
\usepackage{enumitem}
\usepackage{subcaption}
\usepackage{cite}
\usepackage{tikz-cd}

\usepackage{pgfplots}
\pgfplotsset{compat=1.17}
\usepgfplotslibrary{groupplots}
\usetikzlibrary{calc}

\newif\ifrealfigures
\realfiguresfalse

\definecolor{aspnavy}{HTML}{0A1628}
\definecolor{aspgold}{HTML}{D4AF37}

\DeclareMathOperator{\supp}{supp}
\DeclareMathOperator*{\argmin}{argmin}

\DeclareMathOperator*{\argmax}{argmax}

\newcommand{\N}{\mathbb{N}}

\newcommand{\R}{\mathbb{R}}

\newcommand{\diag}{\mathrm{diag}}

\def\spn{\mathop{\mathrm{span}}}

\newcommand{\PW}{\mathrm{PW}}                 
\newcommand{\PWz}{\mathrm{PW}^{0}}            
\newcommand{\PWh}{\widehat{\mathrm{PW}}}      
\newcommand{\CPW}{\mathrm{CPW}}               

\newcommand{\bw}{\theta}                      
\newcommand{\crit}{\varepsilon}               
\newcommand{\gain}{\iota}                     
\newcommand{\tP}{\mathsf{P}}                  
\newcommand{\tZ}{\mathsf{P}^{0}}              

\makeatletter
\newtheoremstyle{break}
   {\topsep}{\topsep}%
   {\itshape}{}%
   {\bfseries}{}%
   {\newline}
   {\thmname{#1}\thmnumber{\@ifnotempty{#1}{ }\@upn{#2}}%
    \thmnote{ {\bfseries(#3)}}}%
\makeatother
\theoremstyle{break}
\newtheorem{theorem}{Theorem}
\newtheorem{lemma}[theorem]{Lemma}
\newtheorem{proposition}[theorem]{Proposition}
\newtheorem{corollary}[theorem]{Corollary}
\newtheorem{definition}[theorem]{Definition}
\newtheorem{remark}[theorem]{Remark}
\newtheorem{example}[theorem]{Example}

\def\pathsections{./v03}
\def\pathfigs{\pathsections/figures}

\begin{document}
\title{Uniqueness and Optimal Sampling Sets in the Paley--Wiener Space of Cographs}

\author{Alejandro~Parada-Mayorga,
        Dominique~Guillot,
        and~Sebastian~Cioab\u{a}%
\thanks{A.~Parada-Mayorga is with the Department of Electrical Engineering,
University of Colorado Denver, Denver, CO, USA (e-mail: alejandro.paradamayorga@ucdenver.edu).}%
\thanks{D.~Guillot and S.~Cioab\u{a} are with the Department of Mathematical
Sciences, University of Delaware, Newark, DE, USA
(e-mail: dguillot@udel.edu; cioaba@udel.edu).}
}

\maketitle

\begin{abstract}
We address the calculation of uniqueness sets of bandlimited signals defined on
cographs. Exploiting the cotree representation of a cograph, we show that the
bandwidth of the Paley--Wiener space propagates through the cotree by
subtraction alone, and that every minimal uniqueness set is obtained by
distributing a single conserved quantity --- which we call a \emph{token} ---
from the root of the cotree down to its leaves. This yields a complete
characterization of the minimal uniqueness sets of any Paley--Wiener space of a
cograph, together with a linear-time algorithm that requires neither spectral
decompositions nor geodesic distances. As by-products we obtain a closed-form
expression for the dimension of the Paley--Wiener space in terms of the cotree,
and the identity relating the propagated bandwidth at a vertex to its degree.
For complete multipartite graphs we characterize all minimal uniqueness sets in
closed form, and for threshold graphs we prove that the vertices of lowest
degree always constitute a uniqueness set of any Paley--Wiener space. We also exhibit a three-vertex cograph showing that comparing the degrees of a
set of vertices with the bandwidth is neither a sufficient nor a necessary test
for that set to be a minimal uniqueness set, which delimits the scope of the
closed-form results. In numerical experiments, uniqueness sets computed from a
cograph remain uniqueness sets for the low-frequency space of perturbed versions
of the graph in most cases, although their conditioning deteriorates. This
suggests that cographs can serve as simple models of graphs that are close to
them.
\end{abstract}


\section{Introduction}

The analysis and processing of signals on graphs has become a central topic in
data science, and problems such as sampling and filtering receive extensive
attention in the literature~\cite{ortega_gsp,shuman_magazine,anis2016efficient,chen_sampling1,paradaBN}.
Most results in the field apply to arbitrary graphs. Working at that level of
generality carries a cost. Many algorithms rely on the eigenvalues and eigenvectors of the graph, or on
iterative approximations of them, which limits the size of the graphs that can be
handled in practice. Methods that avoid the eigendecomposition have been
proposed~\cite{sakiyama_ortega}, but they select a sampling set by optimizing a
design criterion and do not describe the uniqueness sets themselves. There is also no consensus about
which approach suits which family of graphs. Closed-form results are valuable
precisely because they build intuition and allow conjectures to be tested, yet
very little can be said about an arbitrary unstructured graph.

Uniqueness and sampling sets for signals on particular families of graphs have
been studied recently in~\cite{paradaBN,paradabnconfdsw,paradabnsampta}, which
analyze equidistant sampling of bandlimited signals on families of graphs whose
local isoperimetric dimension is constant. An algorithm for the calculation of
uniqueness sets in \emph{cographs} was first proposed
in~\cite{cographsconf}, without a proof of correctness. The present paper extends that work: it characterizes all minimal uniqueness sets, with complete proofs, and derives the complexity, dimension and closed-form results listed below. Cographs form a natural family of graphs linked to applications in
orthology analysis~\cite{Khnl2014orthoDeprimeAT,hellmuth1} and community
detection~\cite{cogrphdecphysics}. They include the family of \emph{threshold
graphs}, which occurs in the analysis of power distribution
grids~\cite{deka_powergridstrees}, and the family of complete multipartite
graphs, related to applications in communications and data
science~\cite{Phillips2015MultipartiteGA}.

In this work we exploit the structure of cographs to compute uniqueness sets
efficiently and to obtain closed-form solutions. Working with the cotree
representation, we show that all minimal uniqueness sets of a Paley--Wiener
space on a cograph can be obtained by a single top-down pass over the cotree,
without spectral decompositions and without geodesic distances. Our main
contributions are the following.

\begin{itemize}
\item A \emph{decomposition lemma} (Lemma~\ref{lemma_decomposition}) that treats
      unions and joins uniformly. Both operations are shown to produce either an
      internal direct sum of two subspaces supported on complementary vertex
      sets, or such a direct sum subject to a single scalar gluing constraint,
      the alternative being decided by whether the propagated bandwidth reaches
      a critical value attached to the cotree node.
\item A complete characterization of the minimal uniqueness sets of
      $\PW_{\omega}(G)$ for an arbitrary cograph $G$
      (Theorem~\ref{theorem_cotree_characterization}). The characterization is
      combinatorial: minimal uniqueness sets are in bijection with the
      \emph{admissible labelings} of the cotree, which distribute a conserved
      token from the root to the leaves. Algorithm~\ref{alg_coguniqsets}
      realizes the characterization in $O(\vert V(G)\vert)$ additions and
      comparisons (Theorem~\ref{theorem:mainreslt00}). An equivalent criterion,
      which only counts the samples below each cotree node, certifies whether a
      given set is a minimal uniqueness set
      (Proposition~\ref{prop_nodebalance}).
\item Two consequences of independent interest: a closed-form expression for
      $\dim \PW_{\omega}(G)$ in terms of the cotree alone
      (Corollary~\ref{corollary_dimension}), and the identity
      $\bw(v)=\omega-d(v)$ relating the bandwidth propagated to a vertex to its
      degree (Corollary~\ref{corollary_degree}).
\item A closed-form description of all minimal uniqueness sets of complete
      multipartite graphs (Theorem~\ref{theorem_multipartteuniq}).
\item A proof that in a threshold graph the $\dim\PW_{\omega}(G)$ vertices of
      lowest degree always form a minimal uniqueness set of $\PW_{\omega}(G)$
      (Theorem~\ref{theorem:thrgrpsuniq}).
\item An explicit three-vertex cograph
      (Example~\ref{example_counterexample}) showing that the degree
      condition $\omega-d(v)\geq 0$ does not describe the minimal uniqueness
      sets: a set of $\dim\PW_{\omega}(G)$ vertices that all satisfy it need not
      be a uniqueness set, and it can happen that every minimal uniqueness set
      contains a vertex that violates it. This delimits the scope of the closed-form results and
      explains why the full cotree bookkeeping cannot be dispensed with.
\item Numerical evidence that the uniqueness sets of a cograph remain, in most
      cases, uniqueness sets for the low-frequency space of a perturbed version
      of the graph, together with a measurement of the conditioning that is lost.
\end{itemize}

These results have several implications. First, exploiting the structure of a
specific family of graphs leads both to sharper conclusions about sampling sets
and to more efficient computation. Second, closed-form solutions are attainable
for large and useful families of graphs. Third, the results highlight the role
of tree representations of graphs in the calculation of sampling sets when the
edge weights are binary. Fourth, the numerical evidence suggests
that cographs can serve as simple models of graphs that are close to them.

The paper is organized as follows. Section~\ref{sec_background} introduces
notation and the required background on uniqueness sets, Paley--Wiener spaces
and cographs. Section~\ref{sec_mainresults} states the main results.
Section~\ref{sec_uniqcographs} develops the theory of uniqueness sets under
unions, joins and complements on which the cotree characterization rests.
Section~\ref{sec_threshold} specializes the results to threshold graphs and
complete multipartite graphs. Section~\ref{sec_numexp} reports the numerical
experiments and Section~\ref{sec_conclusions} concludes. All proofs are
collected in the appendices, which form the supplementary material.

\section{Background and preliminaries}\label{sec_background}

In this section we introduce the notation, definitions and preliminary results
required in the rest of the paper.

\subsection{Notation}
For $n \in \N$ we write $[n] := \{1,\dots,n\}$. We identify a vector
$\boldsymbol{f} = (f_1,\dots,f_n)^{T} \in \R^n$ with the function
$\boldsymbol{f}: [n] \to \R$ given by $\boldsymbol{f}(i) = f_i$. Given an
$n\times n$ matrix $\mathbf{A}$ and subsets $S,T \subseteq [n]$, we denote by
$\mathbf{A}_{S,T}$ the submatrix of $\mathbf{A}$ with rows indexed by $S$ and
columns indexed by $T$, and we abbreviate $\mathbf{A}_S := \mathbf{A}_{S,S}$.
For $\boldsymbol{v} \in \R^n$, $\boldsymbol{v}_S$ denotes the restriction of
$\boldsymbol{v}$ to the entries indexed by $S$. The matrices in
$\R^{m \times n}$ with all entries equal to $0$ and to $1$ are denoted by
$\mathbf{0}_{m \times n}$ and $\mathbf{1}_{m \times n}$, and the corresponding
vectors in $\R^{n}$ by $\mathbf{0}_{n}$ and $\mathbf{1}_{n}$. For
$\boldsymbol{g}\in\R^{n}$ we write
$\overline{\boldsymbol{g}} := \frac{1}{n}\sum_{i=1}^{n}\boldsymbol{g}(i)$
for its mean. Given disjoint vertex sets $V_1,V_2$ and
$\boldsymbol{g}_i\in\R^{V_i}$, the vector
$\boldsymbol{g}_1 \oplus \boldsymbol{g}_2 \in \R^{V_1\cup V_2}$ is the one that
restricts to $\boldsymbol{g}_i$ on $V_i$.

\subsection{Uniqueness sets}
Central to this paper is the notion of a uniqueness set.

\begin{definition}\label{Duniq}
Let $U$ be a subspace of $\R^n$. A subset $S \subseteq [n]$ is a
\emph{uniqueness set for $U$} if for all $\boldsymbol{g}, \boldsymbol{h} \in U$
the condition $\boldsymbol{g}(i) = \boldsymbol{h}(i)$ for all $i \in S$ implies
$\boldsymbol{g} = \boldsymbol{h}$. A uniqueness set is \emph{minimal} if it does
not contain a uniqueness set as a proper subset.
\end{definition}

Equivalently, $S$ is a uniqueness set for $U$ if and only if for every
$\boldsymbol{f} \in U$ the condition $\boldsymbol{f}(i) = 0$ for all $i \in S$
implies $\boldsymbol{f} = \mathbf{0}_n$. In particular $S=\emptyset$ is a
(minimal) uniqueness set for the trivial subspace $U=\{\mathbf{0}_n\}$. The
following elementary result is the computational tool used throughout.

\begin{proposition}\label{Pminor}
Let $U$ be a $k$-dimensional subspace of $\R^n$, let
$\{\boldsymbol{w}_1, \dots, \boldsymbol{w}_k\}$ be any basis of $U$, and let
$\mathbf{W} \in \R^{n\times k}$ be the matrix with columns
$\boldsymbol{w}_1,\dots,\boldsymbol{w}_k$. The following are equivalent for
$S \subseteq [n]$:
\begin{enumerate}
\item $S$ is a minimal uniqueness set for $U$;
\item $\vert S\vert = k$ and $\det \mathbf{W}_{S,[k]} \neq 0$.
\end{enumerate}
\end{proposition}
\begin{proof}
See Appendix~\ref{appendix_propositionPminor}.
\end{proof}

Proposition~\ref{Pminor} is stated for an arbitrary basis; in particular the
criterion does not depend on which basis is chosen, since a change of basis
multiplies $\mathbf{W}_{S,[k]}$ on the right by an invertible matrix.

\subsection{The Paley--Wiener spaces of a graph}
Let $G = (V(G),E(G))$ be a simple graph on $n$ vertices with adjacency matrix
$\mathbf{A}$ and Laplacian $\mathbf{L}_G := \mathbf{D}-\mathbf{A}$, where
$\mathbf{D}=\diag(d(v_1),\dots,d(v_n))$ and $d(v_i)$ is the degree of $v_i$. Let
$0 = \lambda_1 \leq \lambda_2 \leq \dots \leq \lambda_n$ be the eigenvalues of
$\mathbf{L}_G$ and let $\boldsymbol{w}_1,\dots,\boldsymbol{w}_n$ be an
associated orthogonal basis of eigenvectors, chosen once and for all so that
$\boldsymbol{w}_1 = \mathbf{1}_{n}$. We identify functions
$\boldsymbol{f}: V(G) \to \R$ with vectors in $\R^{\vert V(G)\vert}$.

\begin{definition}\label{DPW}
Let $G$ be a graph on $n$ vertices and let $\omega \in \R$. We define
\begin{align}
\PW_\omega(G)  &:= \spn\{\boldsymbol{w}_i : \lambda_i \leq \omega\},\label{eq_defPW}\\
\PWz_\omega(G) &:= \spn\{\boldsymbol{w}_i : i \geq 2 \text{ and } \lambda_i \leq \omega\},\label{eq_defPWz}\\
\PWh_\omega(G) &:= \spn\{\mathbf{1}_n\} \oplus \PWz_\omega(G),\label{eq_defPWh}\\
\CPW_\omega(G) &:= \spn\{\boldsymbol{w}_i : i \geq 2 \text{ and } \lambda_i \geq \omega\},\label{eq_defCPW}
\end{align}
called respectively the \emph{Paley--Wiener}, the \emph{modified}, the
\emph{extended} and the \emph{complementary} Paley--Wiener space of $G$ at
bandwidth $\omega$. The parameter $\omega$ is referred to as the
\emph{bandwidth} of the space.
\end{definition}

Let $k$ denote the number of eigenvalues of $\mathbf{L}_G$ that are at most
$\omega$, that is, $k = \vert\{i : \lambda_i \leq \omega\}\vert$. Then
\begin{equation}\label{eq_dimensions}
\dim \PW_\omega(G) = k,\qquad
\dim \PWz_\omega(G) = (k-1)^{+},
\end{equation}
where $x^{+}:=\max\{x,0\}$,
\begin{equation}\label{eq_dimCPW}
\dim \CPW_\omega(G) = \vert\{i \geq 2 : \lambda_i \geq \omega\}\vert,
\end{equation}
and
\begin{equation}\label{eq_PWhat}
\dim \PWh_\omega(G) = \dim\PWz_\omega(G)+1 =
\begin{cases}
k & \text{if } \omega \geq 0,\\
1 & \text{if } \omega < 0 .
\end{cases}
\end{equation}

Three comments on Definition~\ref{DPW} are in order, because the differences
between the four spaces drive the entire analysis.

First, we allow $\omega$ to be negative. This is not a formality: bandwidths
propagate through a cotree by subtraction and become negative on deep branches,
and the results below are only uniform if negative bandwidths are admitted.

Second, $\PWh_\omega(G) = \PW_\omega(G)$ whenever $\omega \geq 0$, but the two
spaces differ when $\omega<0$: in that case $\PW_\omega(G) = \{\mathbf{0}_n\}$
whereas $\PWh_\omega(G) = \spn\{\mathbf{1}_n\}$. The extended space is the
correct object to propagate down a cotree, because a constant signal on a branch
is always visible from that branch even when no eigenvector of the branch is
retained. Working with $\PW$ instead of $\PWh$ is one of the reasons why a naive
sign test on the propagated bandwidth fails; see item~2 of
Example~\ref{example_counterexample}.

Third, the inequality $\lambda_i \geq \omega$ in~\eqref{eq_defCPW} is
\emph{non-strict}, and the index $i=1$ is excluded. Both choices are forced by
Theorem~\ref{theorem_usetscomplt}, which identifies $\CPW_\omega(G)$ with a
modified Paley--Wiener space of the complement graph: the eigenvalue of
$\boldsymbol{w}_i$ in $G^{c}$ is $n-\lambda_i$, and $n-\lambda_i \leq n-\omega$
is equivalent to $\lambda_i \geq \omega$, with the same sense of inequality on
both sides. Equivalently,
$\CPW_\omega(G) = \spn\{\boldsymbol{w}_i : \lambda_i\geq\omega\}\cap\mathbf{1}_n^{\perp}$,
a description that does not refer to the indexing. Note that for $\omega\geq0$
the dimension of $\CPW_\omega(G)$ equals $n-k$ unless $\lambda_i=\omega$ for some
$i\geq2$, in which case it is larger. With a strict inequality
in~\eqref{eq_defCPW} the identification with a space of $G^{c}$ would fail
precisely in that case.

Proposition~\ref{Pminor} specializes immediately to these spaces.

\begin{corollary}\label{CminorModifCPW}
Let $G$ be a simple graph on $n$ vertices, let
$\mathbf{W} = [\boldsymbol{w}_1,\dots,\boldsymbol{w}_n] \in \R^{n \times n}$ be a
matrix whose columns form an orthogonal basis of eigenvectors of $\mathbf{L}_G$
associated with $0=\lambda_1\leq\dots\leq\lambda_n$ and with
$\boldsymbol{w}_1 = \mathbf{1}_n$, and let
$k = \vert\{i:\lambda_i\leq\omega\}\vert$. Then, for $S \subseteq V(G)$:
\begin{enumerate}
\item $S$ is a minimal uniqueness set for $\PW_\omega(G)$ if and only if
      $\vert S\vert = k$ and $\mathbf{W}_{S,[k]}$ is nonsingular;
\item $S$ is a minimal uniqueness set for $\PWz_\omega(G)$ if and only if
      $\vert S\vert = (k-1)^{+}$ and $\mathbf{W}_{S,\{2,\dots,k\}}$ is
      nonsingular;
\item $S$ is a minimal uniqueness set for $\CPW_\omega(G)$ if and only if
      $\vert S\vert = \vert I\vert$ and $\mathbf{W}_{S,I}$ is nonsingular, where
      $I := \{i \geq 2 : \lambda_i \geq \omega\}$;
\item if $\omega\geq 0$, $S$ is a minimal uniqueness set for $\PWh_\omega(G)$ if
      and only if it is one for $\PW_\omega(G)$; if $\omega<0$, $S$ is a minimal
      uniqueness set for $\PWh_\omega(G)$ if and only if $\vert S\vert = 1$.
\end{enumerate}
\end{corollary}
\begin{proof}
Immediate from Proposition~\ref{Pminor} applied to each of the bases
in~\eqref{eq_defPW}--\eqref{eq_defCPW}; for item~4 note that
$\PWh_\omega(G)=\spn\{\mathbf{1}_n\}$ when $\omega<0$, and every singleton is a
minimal uniqueness set for a space of constants.
\end{proof}

When $\mathbf{L}_G$ has repeated eigenvalues the choice of orthogonal eigenbasis is
not unique; by the remark after Proposition~\ref{Pminor}, the conclusions of
Corollary~\ref{CminorModifCPW} do not depend on that choice. Orthogonality matters
in items~2 and~3 when $G$ is disconnected: the eigenvalue $0$ is then repeated,
and only orthogonality to $\boldsymbol{w}_1=\mathbf{1}_n$ guarantees that
$\{\boldsymbol{w}_i\}_{i=2}^{k}$ spans $\PWz_\omega(G)$.


\subsection{Cographs and cotrees}\label{sec_cographs}

\begin{figure}[t]
    \centering
\begin{tikzpicture}[
    vtx/.style   = {circle, fill=aspnavy, draw=aspnavy, inner sep=0pt, minimum size=4.2pt},
    edg/.style   = {aspnavy, line width=0.7pt},
    new/.style   = {aspgold, line width=0.8pt},
    grp/.style   = {rounded corners=3pt, draw=aspnavy!25, dashed, line width=0.5pt},
    lbl/.style   = {aspnavy, font=\normalsize},
    op/.style    = {aspnavy, font=\normalsize},
    scale=1.4, every node/.style={transform shape=false}]

\begin{scope}[yshift=0cm]
  \node[vtx] (a1) at (0.00, 0.00) {};
  \node[vtx] (a2) at (0.72, 0.46) {};
  \node[vtx] (a3) at (0.72,-0.46) {};
  \draw[edg] (a1)--(a2)  (a1)--(a3);
  \draw[grp] (-0.24,-0.72) rectangle (0.96,0.72);
  \node[lbl] at (0.36,-0.98) {$G_1$};

  \node[vtx] (b1) at (1.74, 0.34) {};
  \node[vtx] (b2) at (1.74,-0.34) {};
  \draw[edg] (b1)--(b2);
  \draw[grp] (1.50,-0.72) rectangle (1.98,0.72);
  \node[lbl] at (1.74,-0.98) {$G_2$};

  \node[op] at (2.36,0.02) {$\cup$};

  \draw[-latex, aspnavy!60, line width=0.6pt] (2.66,0.02) -- (3.14,0.02);

  \node[vtx] (c1) at (3.50, 0.00) {};
  \node[vtx] (c2) at (4.22, 0.46) {};
  \node[vtx] (c3) at (4.22,-0.46) {};
  \node[vtx] (d1) at (5.24, 0.34) {};
  \node[vtx] (d2) at (5.24,-0.34) {};
  \draw[edg] (c1)--(c2) (c1)--(c3) (d1)--(d2);
  \node[lbl] at (4.37,-0.98) {$G_1\cup G_2$};
\end{scope}

\begin{scope}[yshift=-2.45cm]
  \node[vtx] (e1) at (0.00, 0.00) {};
  \node[vtx] (e2) at (0.72, 0.46) {};
  \node[vtx] (e3) at (0.72,-0.46) {};
  \draw[edg] (e1)--(e2) (e1)--(e3);
  \draw[grp] (-0.24,-0.72) rectangle (0.96,0.72);
  \node[lbl] at (0.36,-0.98) {$G_1$};

  \node[vtx] (f1) at (1.74, 0.34) {};
  \node[vtx] (f2) at (1.74,-0.34) {};
  \draw[edg] (f1)--(f2);
  \draw[grp] (1.50,-0.72) rectangle (1.98,0.72);
  \node[lbl] at (1.74,-0.98) {$G_2$};

  \node[op] at (2.36,0.02) {$\vee$};

  \draw[-latex, aspnavy!60, line width=0.6pt] (2.66,0.02) -- (3.14,0.02);

  \node[vtx] (g1) at (3.50, 0.00) {};
  \node[vtx] (g2) at (4.22, 0.46) {};
  \node[vtx] (g3) at (4.22,-0.46) {};
  \node[vtx] (h1) at (5.24, 0.34) {};
  \node[vtx] (h2) at (5.24,-0.34) {};
  \draw[new] (g1)--(h1) (g1)--(h2) (g2)--(h1) (g2)--(h2) (g3)--(h1) (g3)--(h2);
  \draw[edg] (g1)--(g2) (g1)--(g3) (h1)--(h2);
  \node[lbl] at (4.37,-0.98) {$G_1\vee G_2$};
\end{scope}
\end{tikzpicture}
	\caption{Top: the union of two graphs. Bottom: the join of two graphs.}
	\label{fig_unionjoinops}
\end{figure}
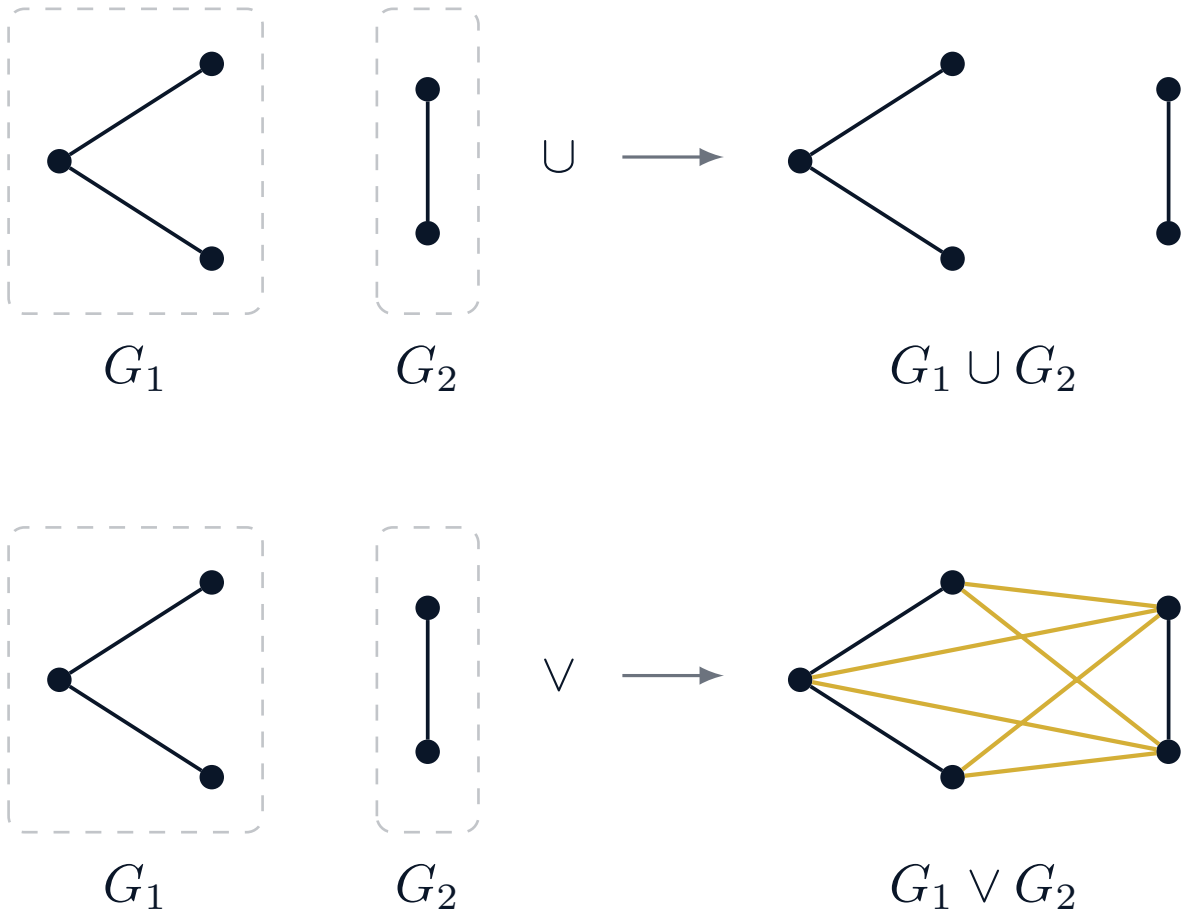

We recall the operations used to build cographs. Let $G$ and $H$ be graphs on
disjoint vertex sets. The \emph{union} $G\cup H$ is the graph on
$V(G)\cup V(H)$ with $ab \in E(G\cup H)$ if and only if $ab\in E(G)$ or
$ab \in E(H)$. The \emph{join} $G \vee H$ is the graph on $V(G)\cup V(H)$ with
$ab\in E(G\vee H)$ if and only if $ab\in E(G)$, or $ab\in E(H)$, or $a$ and $b$
lie in different factors; both operations are illustrated in
Fig.~\ref{fig_unionjoinops}. The \emph{complement} of $G$ is
$G^{c} := (V(G), E(G)^{c})$. These are related by
$G \vee H = (G^{c} \cup H^{c})^{c}$.

\begin{definition}\label{def_cograph}
A \emph{cograph} (or \emph{complement-reducible graph}) is defined recursively:
isolated vertices are cographs; and if $G$ and $H$ are cographs on disjoint
vertex sets, then so are $G\vee H$ and $G\cup H$.
\end{definition}

Equivalently~\cite{corneil1981complement}, cographs are obtained from isolated
vertices by complements and unions, and a graph is a cograph if and only if it
contains no induced path on four vertices. The equivalence of the two recursive
definitions follows from $G\vee H = (G^{c}\cup H^{c})^{c}$ in one direction, and
in the other from the fact that every nontrivial connected induced subgraph of
such a graph has a disconnected complement~\cite[Theorem~2]{corneil1981complement}:
if $G_1,\dots,G_k$ are the connected components of $G^{c}$ then
$G = G_1^{c}\vee\dots\vee G_k^{c}$ with each $G_i^{c}$ an induced subgraph
of~$G$.

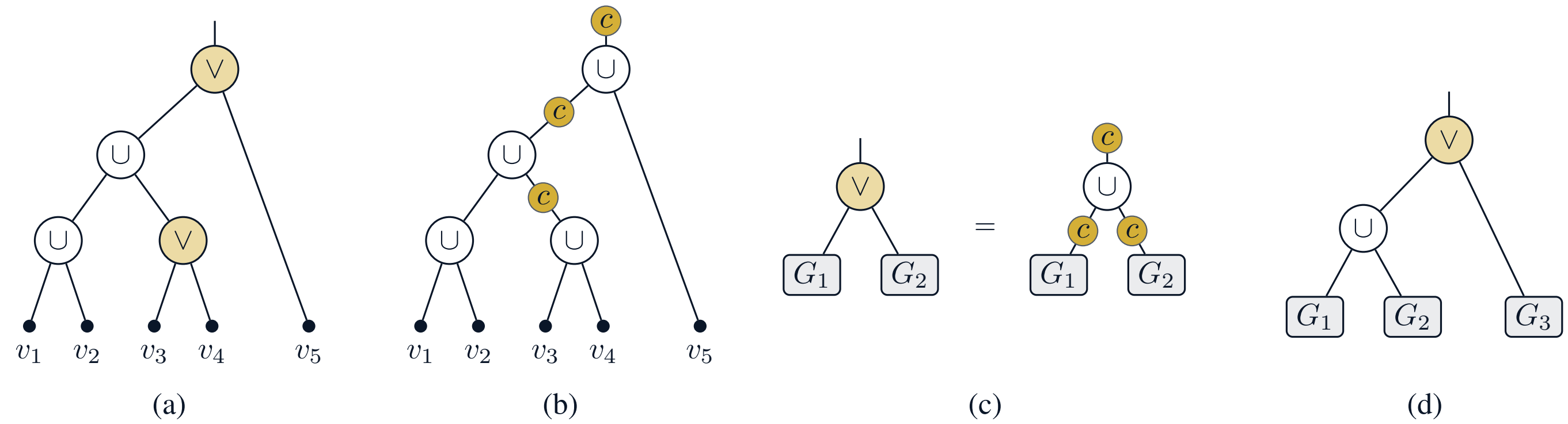
\begin{figure*}[t]
	\centering
\begin{tikzpicture}[scale=1.07,
    un/.style  = {circle, draw=aspnavy, fill=white,       line width=0.6pt,
                  inner sep=0pt, minimum size=5.4mm, font=\normalsize, text=aspnavy},
    jn/.style  = {circle, draw=aspnavy, fill=aspgold!45,  line width=0.6pt,
                  inner sep=0pt, minimum size=5.4mm, font=\normalsize, text=aspnavy},
    vtx/.style = {circle, fill=aspnavy, draw=aspnavy, inner sep=0pt, minimum size=3.8pt},
    gbx/.style = {rounded corners=2pt, draw=aspnavy, fill=aspnavy!8, line width=0.6pt,
                  inner sep=2pt, minimum width=6.5mm, minimum height=4.6mm,
                  font=\normalsize, text=aspnavy},
    edg/.style = {aspnavy, line width=0.6pt},
    cbadge/.style  = {circle, fill=aspgold, draw=aspnavy!70, line width=0.4pt,
                  inner sep=0pt, minimum size=3.4mm, font=\normalsize, text=aspnavy},
    vl/.style  = {font=\normalsize, text=aspnavy, inner sep=1pt},
    pl/.style  = {font=\normalsize, text=aspnavy}]

\begin{scope}[xshift=0cm]
  \node[vtx] (a1) at (0.00,0) {};  \node[vl] at (0.00,-0.30) {$v_1$};
  \node[vtx] (a2) at (0.62,0) {};  \node[vl] at (0.62,-0.30) {$v_2$};
  \node[vtx] (a3) at (1.34,0) {};  \node[vl] at (1.34,-0.30) {$v_3$};
  \node[vtx] (a4) at (1.96,0) {};  \node[vl] at (1.96,-0.30) {$v_4$};
  \node[vtx] (a5) at (3.00,0) {};  \node[vl] at (3.00,-0.30) {$v_5$};

  \node[un] (aB) at (0.31,0.92) {$\cup$};
  \node[jn] (aC) at (1.65,0.92) {$\vee$};
  \node[un] (aA) at (0.98,1.84) {$\cup$};
  \node[jn] (aR) at (1.99,2.76) {$\vee$};

  \draw[edg] (aB)--(a1) (aB)--(a2) (aC)--(a3) (aC)--(a4);
  \draw[edg] (aA)--(aB) (aA)--(aC) (aR)--(aA) (aR)--(a5);
  \draw[edg] (aR)--(1.99,3.28);
  \node[pl] at (1.50,-0.86) {(a)};
\end{scope}

\begin{scope}[xshift=4.2cm]
  \node[vtx] (b1) at (0.00,0) {};  \node[vl] at (0.00,-0.30) {$v_1$};
  \node[vtx] (b2) at (0.62,0) {};  \node[vl] at (0.62,-0.30) {$v_2$};
  \node[vtx] (b3) at (1.34,0) {};  \node[vl] at (1.34,-0.30) {$v_3$};
  \node[vtx] (b4) at (1.96,0) {};  \node[vl] at (1.96,-0.30) {$v_4$};
  \node[vtx] (b5) at (3.00,0) {};  \node[vl] at (3.00,-0.30) {$v_5$};

  \node[un] (bB) at (0.31,0.92) {$\cup$};
  \node[un] (bC) at (1.65,0.92) {$\cup$};
  \node[un] (bA) at (0.98,1.84) {$\cup$};
  \node[un] (bR) at (1.99,2.76) {$\cup$};

  \draw[edg] (bB)--(b1) (bB)--(b2) (bC)--(b3) (bC)--(b4);
  \draw[edg] (bA)--(bB) (bR)--(b5);
  \draw[edg] (bA)-- node[cbadge]{$c$} (bC);
  \draw[edg] (bR)-- node[cbadge]{$c$} (bA);
  \draw[edg] (bR)--(1.99,3.28);
  \node[cbadge] at (1.99,3.28) {$c$};
  \node[pl] at (1.50,-0.86) {(b)};
\end{scope}

\begin{scope}[xshift=8.4cm, yshift=0.55cm]
  \node[gbx] (c1) at (0.00,0) {$G_1$};
  \node[gbx] (c2) at (1.05,0) {$G_2$};
  \node[jn]  (cR) at (0.52,0.95) {$\vee$};
  \draw[edg] (cR)--(c1) (cR)--(c2);
  \draw[edg] (cR)--(0.52,1.47);

  \node[font=\small, text=aspnavy] at (1.86,0.50) {$=$};

  \node[gbx] (d1) at (2.65,0) {$G_1$};
  \node[gbx] (d2) at (3.70,0) {$G_2$};
  \node[un]  (dR) at (3.17,0.95) {$\cup$};
  \draw[edg] (dR)-- node[cbadge]{$c$} (d1);
  \draw[edg] (dR)-- node[cbadge]{$c$} (d2);
  \draw[edg] (dR)--(3.17,1.47);
  \node[cbadge] at (3.17,1.47) {$c$};
  \node[pl] at (1.86,-0.86-0.55+0.0) {(c)};
\end{scope}

\begin{scope}[xshift=13.8cm, yshift=0.10cm]
  \node[gbx] (e1) at (0.00,0) {$G_1$};
  \node[gbx] (e2) at (1.05,0) {$G_2$};
  \node[gbx] (e3) at (2.35,0) {$G_3$};
  \node[un]  (eA) at (0.52,0.95) {$\cup$};
  \node[jn]  (eR) at (1.44,1.90) {$\vee$};
  \draw[edg] (eA)--(e1) (eA)--(e2);
  \draw[edg] (eR)--(eA) (eR)--(e3);
  \draw[edg] (eR)--(1.44,2.42);
  \node[pl] at (1.18,-0.96) {(d)};
\end{scope}
\end{tikzpicture}
	\caption{(a) The cotree of the cograph
	$G=\left(\left(\{v_{1}\}\cup\{v_{2}\}\right)\cup\left(\{v_{3}\}\vee\{v_{4}\}\right)\right)\vee\{v_{5}\}$.
	(b) The same cograph represented with complements and unions.
	(c) A tree representation of the identity $G_{1}\vee G_{2}=(G_{1}^{c}\cup G_{2}^{c})^{c}$.
	(d) A cotree in which the leaves are smaller cographs $G_{1},G_{2},G_{3}$ rather than single vertices.}
	\label{fig_cotreerep}
\end{figure*}

A cograph is represented by a rooted binary tree, its \emph{cotree}, whose
internal nodes are labeled by the operations $\cup$ and $\vee$. Two conventions
appear in the literature and both are used in this paper; we fix them here to
avoid ambiguity.

\begin{definition}\label{def_cotree}
A \emph{full cotree} of a cograph $G$ is a rooted binary tree $T$ whose leaves
are in bijection with $V(G)$ and whose internal nodes are labeled $\cup$ or
$\vee$, such that $G$ is obtained by applying the labeled operations bottom-up.
A \emph{reduced cotree} is defined in the same way except that leaves may be
labeled by cographs rather than by single vertices.
\end{definition}

Figure~\ref{fig_cotreerep}(a) shows a full cotree, and
Figure~\ref{fig_cotreerep}(d) a reduced one. All results in
Sections~\ref{sec_uniqcographs} and~\ref{sec_threshold} are stated for full
cotrees, because the bookkeeping is carried out at the level of individual
vertices. A reduced cotree is used only when the uniqueness sets of its leaf
cographs are known by other means, in which case the recursion of
Theorem~\ref{theorem_cotree_characterization} may be stopped at those leaves.
Every cograph admits a full cotree with $\vert V(G)\vert$ leaves and
$\vert V(G)\vert-1$ internal nodes, computable in linear
time~\cite{corneil1985linear}.

For a node $c$ of a cotree $T$ we write $G_c$ for the cograph induced on the
leaves below $c$ and $n_c := \vert V(G_c)\vert$. If $c$ is internal with
children $c_1,c_2$, then $G_c = G_{c_1}\cup G_{c_2}$ or
$G_c = G_{c_1}\vee G_{c_2}$ according to the label of $c$.

\subsection{Threshold graphs and complete multipartite graphs}
\label{sec_defthreshold}

\begin{figure}[t]
	\centering
    \setlength{\abovecaptionskip}{0pt}
\begin{tikzpicture}[scale=1.1,
    un/.style  = {circle, draw=aspnavy, fill=white,      line width=0.6pt,
                  inner sep=0pt, minimum size=5.0mm, font=\normalsize, text=aspnavy},
    jn/.style  = {circle, draw=aspnavy, fill=aspgold!45, line width=0.6pt,
                  inner sep=0pt, minimum size=5.0mm, font=\normalsize, text=aspnavy},
    vtx/.style = {circle, fill=aspnavy, draw=aspnavy, inner sep=0pt, minimum size=3.8pt},
    edg/.style = {aspnavy, line width=0.6pt},
    grp/.style = {rounded corners=3pt, draw=aspnavy!30, dashed, line width=0.5pt},
    vl/.style  = {font=\normalsize, text=aspnavy, inner sep=1.5pt},
    gl/.style  = {font=\normalsize, text=aspnavy!75, inner sep=1pt},
    pl/.style  = {font=\normalsize, text=aspnavy}]

\begin{scope}[xshift=0cm]
  \node[vtx] (v1) at (0.00,0) {}; \node[vl, below=2pt]      at (v1) {$v_1$};
  \node[vtx] (v2) at (0.95,0.00) {}; \node[vl, below=2pt]      at (v2) {$v_2$};
  \node[vtx] (v3) at (1.75,0.80) {}; \node[vl, right=1pt]  at (v3) {$v_3$};
  \node[vtx] (v4) at (2.55,1.60) {}; \node[vl, right=1pt]  at (v4) {$v_4$};
  \node[vtx] (v5) at (3.35,2.40) {}; \node[vl, right=1pt]  at (v5) {$v_5$};

  \node[un] (c1) at (0.45,0.80) {$\cup$};
  \node[jn] (c2) at (1.05,1.60) {$\vee$};
  \node[un] (c3) at (1.65,2.40) {$\cup$};
  \node[jn] (c4) at (2.25,3.20) {$\vee$};

  \draw[edg] (c1)--(v1) (c1)--(v2);
  \draw[edg] (c2)--(c1) (c2)--(v3);
  \draw[edg] (c3)--(c2) (c3)--(v4);
  \draw[edg] (c4)--(c3) (c4)--(v5);
  \draw[edg] (c4)--(2.25,3.66);
  \node[pl] at (1.70,-0.62) {(a)};
\end{scope}

\begin{scope}[xshift=4.95cm, yshift=0.35cm]
  \node[vtx] (w4) at (0.00,2.05) {}; \node[vl, left=1pt] at (w4) {$v_4$};
  \node[vtx] (w2) at (0.00,0.95) {}; \node[vl, left=3pt] at (w2) {$v_2$};
  \draw[grp] (-0.5,0.62) rectangle (0.25,2.46);
  \node[gl] at (0.00,2.74) {$I$};

  \node[vtx] (u5) at (1.70,2.30) {}; \node[vl, above=1pt] at (u5) {$v_5$};
  \node[vtx] (u3) at (2.34,1.40) {}; \node[vl, right=1pt] at (u3) {$v_3$};
  \node[vtx] (u1) at (1.70,0.50) {}; \node[vl, below=2pt] at (u1) {$v_1$};
  \draw[grp] (1.40,0.1) rectangle (2.8,2.72);
  \node[gl] at (2.02,3.00) {$C$};

  \draw[edg] (u5)--(u3) (u3)--(u1) (u5)--(u1);
  \draw[edg] (w4)--(u5);
  \draw[edg] (w2)--(u5);
  \draw[edg] (w2)--(u3);

  \node[gl] at (1.17,-0.28) {$N(v_4)\subseteq N(v_2)$};
  \node[pl] at (1.20,-0.62-0.35) {(b)};
\end{scope}
\end{tikzpicture}
	\caption{(a) The cotree of a threshold graph. (b) An equivalent
	representation of the same threshold graph obtained from the
	characterization in Theorem~\ref{Tthreshold}.}
	\label{fig_thgraphtree}
\end{figure}
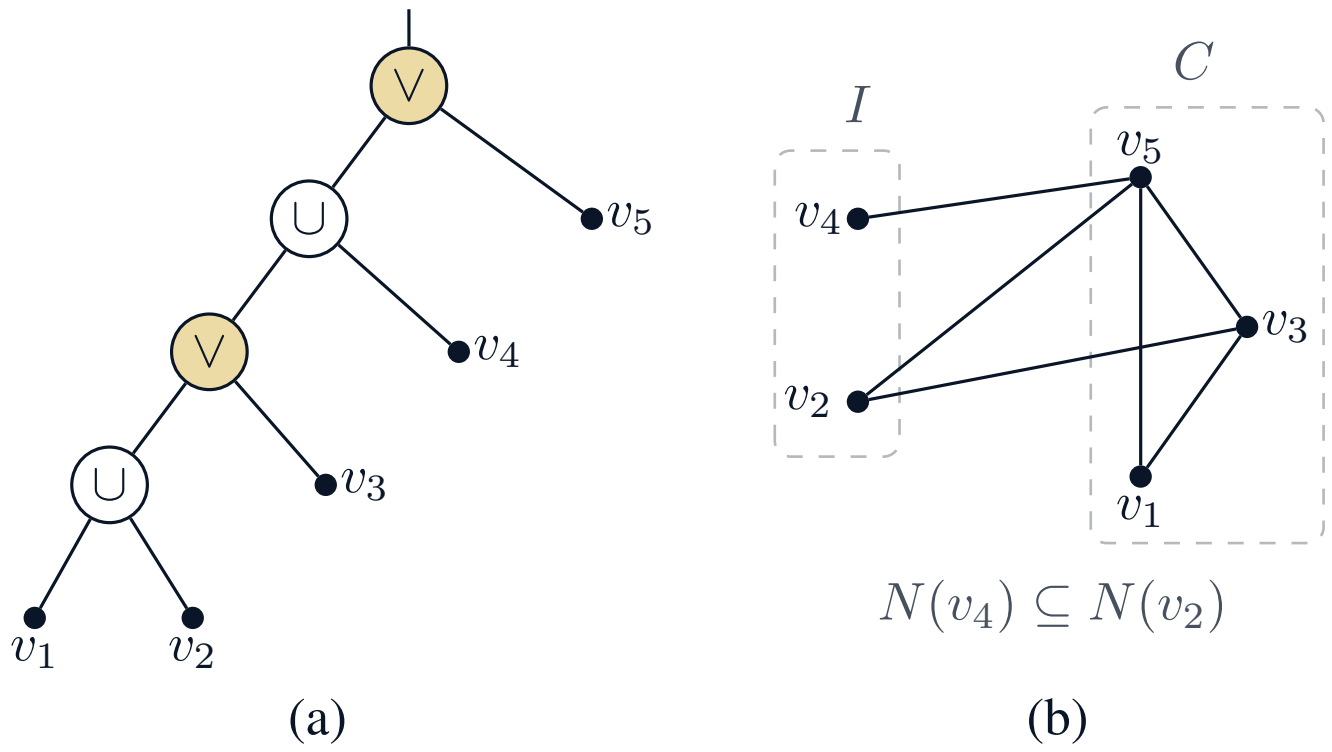

\begin{definition}\label{def_threshold}
A simple graph $G$ is a \emph{threshold graph} if it can be constructed from a
one-vertex graph by repeatedly applying one of the following operations: adding
an isolated vertex, or adding a dominating vertex, that is, a vertex adjacent to
all the vertices already present.
\end{definition}

Threshold graphs are cographs: adding an isolated vertex is a union with
$K_1$ and adding a dominating vertex is a join with $K_1$. Their cotrees are
therefore \emph{caterpillars}: every internal node has at least one leaf child,
as illustrated in Fig.~\ref{fig_thgraphtree}. We encode a threshold graph on $n$
vertices by an ordered binary sequence $\{x_1,\dots,x_{n-1}\}$: starting from
the single vertex $v_1$, the vertex $v_{k+1}$ is added by a union if $x_k=0$ and
by a join if $x_k=1$. This is the encoding used in Section~\ref{sec_threshold}
and Appendix~\ref{appendix:proofthrgrpsuniq}.

Recall that a set of vertices is \emph{independent} if no two of its members are
adjacent, and write $N(a) = \{x \in V : ax \in E\}$ for the neighborhood of
$a$. The following classical characterizations are recorded for reference.

\begin{theorem}[\cite{mahadev1995threshold,bapat2010graphs}]\label{Tthreshold}
The following are equivalent for a simple graph $G = (V,E)$:
\begin{enumerate}
\item $G$ is a threshold graph;
\item there exist a labeling $c: V \to \N$ and $t \in \N$ (the \emph{threshold})
      such that for distinct $a,b \in V$, $ab \in E \iff c(a) + c(b) > t$;
\item there exist a labeling $c: V \to \N$ and $t \in \N$ such that for every
      $S \subseteq V$, $S$ is independent $\iff \sum_{a \in S} c(a) \leq t$;
\item $V$ can be partitioned as $V = C \cup I$ where $C$ induces a maximal
      clique and $I = \{i_1, \dots, i_k\}$ is independent with
      $N(i_1) \subseteq N(i_2) \subseteq \dots \subseteq N(i_k)$;
\item $G$ contains none of $P_4$, $C_4$ and $2K_2$ as an induced subgraph.
\end{enumerate}
\end{theorem}

Property~5 of Theorem~\ref{Tthreshold} has a consequence used in
Appendix~\ref{appendix:proofthrgrpsuniq}: two vertices of equal degree in a
threshold graph have the same neighbors outside themselves, and are therefore
interchangeable by an automorphism of $G$; see
Lemma~\ref{lemma_thresholdstructure}.

\begin{definition}\label{def_multipartite}
Let $K_{1},\dots,K_{q}$, $q\geq 2$, be complete graphs on disjoint vertex sets
$V_{1},\dots,V_{q}$, and set $n_i := \vert V_{i}\vert$ and
$n := \sum_{i=1}^{q} n_i$. The \emph{complete multipartite graph} with parts
$V_1,\dots,V_q$ is
\begin{equation}\label{eq:defmultpartg}
M \;=\; K_{1}^{c}\vee K_{2}^{c}\vee \cdots \vee K_{q}^{c}
  \;=\; (K_{1}\cup K_{2}\cup \cdots \cup K_{q})^{c}.
\end{equation}
Throughout we order the parts so that $n_1 \leq n_2 \leq \dots \leq n_q$.
\end{definition}

\section{Main Results}\label{sec_mainresults}

This section states the main results of the paper. The proofs are
given in the appendices, and the results they rest on are developed in
Section~\ref{sec_uniqcographs}.

All the results rest on three quantities attached to the nodes of a full cotree:
the bandwidth that reaches the node, the critical value with which that bandwidth
is compared, and the outcome of the comparison, which we call the gain. A label
on each node then distributes the gains among the leaves.

\begin{definition}[Propagated bandwidth, critical value, gain]\label{def_bookkeeping}
Let $G$ be a cograph with full cotree $T$ and let $\omega\in\R$. The
\emph{propagated bandwidth} $\bw : T \to \R$ is defined top-down by
$\bw(\mathrm{root}) := \omega$ and, for an internal node $c$ with children
$c_1,c_2$,
\begin{equation}\label{eq_bwprop}
\bw(c_i) :=
\begin{cases}
\bw(c) & \text{if $c$ is a union node},\\[2pt]
\bw(c) - n_{c_{3-i}} & \text{if $c$ is a join node},
\end{cases}
\qquad i=1,2 .
\end{equation}
The \emph{critical value} of an internal node $c$ is
\begin{equation}\label{eq_crit}
\crit(c) := \begin{cases} 0 & \text{if $c$ is a union node},\\ n_c & \text{if $c$ is a join node},\end{cases}
\end{equation}
and its \emph{gain} is the indicator
\begin{equation}\label{eq_gain}
\gain(c) := \mathbf{1}\!\left[\bw(c) \geq \crit(c)\right] \in \{0,1\}.
\end{equation}
\end{definition}

The propagated bandwidth is obtained from $\omega$ by subtractions alone, and
$\crit(c)$ and $n_c$ are read off the cotree, so all three quantities are
available after one traversal of $T$ using only additions and comparisons.

The label attached to a node $c$ records which of two sampling problems has to
be solved on the subgraph $G_c$. We use two symbols, $\tP$ and $\tZ$, with the
following meaning:
\begin{itemize}
\item $\tau(c)=\tP$ (\emph{full}): the samples taken in $V(G_c)$ must form a
      minimal uniqueness set for the extended space $\PWh_{\bw(c)}(G_c)$, which
      contains the constant signals on $G_c$;
\item $\tau(c)=\tZ$ (\emph{modified}): the samples taken in $V(G_c)$ must form a
      minimal uniqueness set for the modified space $\PWz_{\bw(c)}(G_c)$, from
      which the constant signals have been removed.
\end{itemize}
The symbols $\tP$ and $\tZ$ are only labels, not spaces; the superscript is a
reminder of the space $\PWz$. Since
$\dim\PWh_{\bw(c)}(G_c)=\dim\PWz_{\bw(c)}(G_c)+1$ by~\eqref{eq_PWhat}, a node
labeled $\tP$ requires exactly one sample more than the same node labeled
$\tZ$. At a leaf $v$ the two spaces are $\R$ and $\{0\}$, so $\tau(v)=\tP$ means
that $v$ is sampled and $\tau(v)=\tZ$ means that it is not. The labels cannot be
chosen independently of each other: those of the two children of a node are
constrained by the label of the node and by its gain, as follows.

\begin{definition}[Admissible labeling]\label{def_admissible}
Let $G$ be a cograph with full cotree $T$ and let $\omega\in\R$. An
\emph{admissible labeling} of $T$ is a map $\tau$ that assigns to each node of
$T$ one of the two labels $\tP$ (full) or $\tZ$ (modified), such that
$\tau(\mathrm{root}) = \tP$ and, for every internal node $c$ with children
$c_1,c_2$,
\begin{equation}\label{eq_tokenbalance}
\mathbf{1}[\tau(c_1)=\tP] + \mathbf{1}[\tau(c_2)=\tP]
\;=\;
\mathbf{1}[\tau(c)=\tP] + \gain(c),
\end{equation}
where $\mathbf{1}[\cdot]$ equals $1$ if the condition in brackets holds and $0$
otherwise. We write $S(\tau) := \{v \in V(G) : \tau(v) = \tP\}$ for the set of
leaves labeled $\tP$, that is, the set of sampled vertices.
\end{definition}

Equation~\eqref{eq_tokenbalance} is a conservation law. Call \emph{token} the
one additional sample that distinguishes the label $\tP$ from the label $\tZ$: a
node labeled $\tP$ carries one token and a node labeled $\tZ$ carries none.
Read top-down, each node $c$ passes on to its children the token it carries, if
any, plus $\gain(c)$ additional tokens created at $c$, and each child receives
at most one. The right-hand side of~\eqref{eq_tokenbalance} is always $0$, $1$
or $2$, so an admissible labeling always exists. When it equals $0$ both
children are labeled $\tZ$, and when it equals $2$ both are labeled $\tP$.
When it equals $1$ exactly one child is labeled $\tP$, and the choice of which
one is free; it is exactly this freedom that generates the different minimal
uniqueness sets.

Our central result is that this combinatorial bookkeeping captures the minimal
uniqueness sets exactly.

\begin{theorem}[Cotree characterization]\label{theorem_cotree_characterization}
Let $G$ be a cograph with full cotree $T$ and let $\omega \in \R$. A set
$S \subseteq V(G)$ is a minimal uniqueness set for $\PWh_{\omega}(G)$ if and
only if $S = S(\tau)$ for some admissible labeling $\tau$ of $T$. In
particular, for $\omega\geq 0$ the minimal uniqueness sets of $\PW_{\omega}(G)$
are exactly the sets $S(\tau)$.
\end{theorem}
\begin{proof}
See Appendix~\ref{appendix_cotree_characterization}.
\end{proof}

Theorem~\ref{theorem_cotree_characterization} is a complete characterization:
it produces every minimal uniqueness set and nothing else. Two closed-form
consequences follow at once by counting tokens.

\begin{corollary}[Dimension from the cotree]\label{corollary_dimension}
Let $G$ be a cograph with full cotree $T$ and let $\omega \in \R$. Then
\begin{equation}\label{eq_dimformula}
\dim \PWh_{\omega}(G) \;=\; 1 + \sum_{c \text{ internal}} \gain(c),
\end{equation}
and $\dim\PW_\omega(G)$ equals the same quantity whenever $\omega\geq0$. In
particular $\dim\PW_{\omega}(G)$ is computable from the cotree with
$\vert V(G)\vert -1$ comparisons and no spectral information.
\end{corollary}
\begin{proof}
See Appendix~\ref{appendix_corollaries}.
\end{proof}

\begin{corollary}[Propagated bandwidth and degree]\label{corollary_degree}
Let $G$ be a cograph with full cotree $T$, let $\omega\in\R$, and let
$v\in V(G)$ be a leaf. Then
\begin{equation}\label{eq_bwdegree}
\bw(v) \;=\; \omega - d(v),
\end{equation}
where $d(v)$ is the degree of $v$ in $G$. In particular $\bw(v)$ does not depend
on the cotree chosen for $G$.
\end{corollary}
\begin{proof}
See Appendix~\ref{appendix_corollaries}.
\end{proof}

Corollary~\ref{corollary_degree} identifies the propagated bandwidth with a
purely local quantity, and it is tempting to conclude that a set of
$\dim\PW_\omega(G)$ vertices is a minimal uniqueness set exactly when all of them
satisfy $\omega - d(v) \geq 0$. The following example shows that this is false in
both directions, already on three vertices, and it is the reason why
Theorem~\ref{theorem_cotree_characterization} is stated in terms of labelings
rather than in terms of the sign of $\bw(v)$.

\begin{example}\label{example_counterexample}
Let $G = K_2 \cup K_1$ with $V(G)=\{v_1,v_2,v_3\}$, where $v_1v_2$ is the edge.
The degrees of $v_1,v_2,v_3$ are $1,1,0$ and the Laplacian spectrum is
$\{0,0,2\}$, so for every $0\leq\omega<2$ we have $\dim\PW_{\omega}(G)=2$ and
$\PW_{\omega}(G) = \spn\{(1,1,0)^{T},(0,0,1)^{T}\}$. The minimal uniqueness sets
are therefore $\{v_1,v_3\}$ and $\{v_2,v_3\}$, one vertex from each connected
component. Let
$V_{\bw\geq0}(G) := \{v \in V(G) : \bw(v)\geq 0\} = \{v : d(v)\leq\omega\}$.
\begin{enumerate}
\item \emph{The condition is not sufficient.} Let $\omega = 3/2$. Then
      $V_{\bw\geq0}(G) = V(G)$, and $S=\{v_1,v_2\}$ consists of
      $\dim\PW_{\omega}(G)$ vertices that all satisfy the condition. It is
      nevertheless not a uniqueness set, since $(0,0,1)^{T}$ vanishes on it.
\item \emph{The condition is not necessary.} Let $\omega = 0$. Then
      $V_{\bw\geq0}(G) = \{v_3\}$, so each of the two minimal uniqueness sets
      contains a vertex, $v_1$ or $v_2$, that violates the condition.
\end{enumerate}
\end{example}

Both failures occur at the cotree node of $K_2$. Its gain is $0$, so its two
leaves are glued by a single scalar constraint, and the token that resolves that
constraint may be spent on either of them; a per-vertex sign test cannot express
``one sample, taken from either branch''. In item~1 the test admits both leaves
although the node carries only one token. In item~2 it rejects both, although one
of them must be sampled because a constant signal remains visible on $K_2$; this
is the distinction between $\PW_\omega$ and $\PWh_\omega$ recorded after
Definition~\ref{DPW}.

Theorem~\ref{theorem_cotree_characterization} is constructive, and it
yields the linear-time Algorithm~\ref{alg_coguniqsets} of
Section~\ref{sec_uniqcographs}.

\begin{theorem}[Complexity]\label{theorem:mainreslt00}
Let $G$ be a cograph on $n$ vertices given by a full cotree, and let
$\omega\in\R$. Algorithm~\ref{alg_coguniqsets} returns a minimal uniqueness set
of $\PWh_{\omega}(G)$ using $O(n)$ additions, subtractions and comparisons on
the nodes of the cotree, and $O(n)$ memory. No spectral decomposition and no
geodesic distance is required. Moreover every minimal uniqueness set of
$\PWh_{\omega}(G)$ is returned by some run of the algorithm.
\end{theorem}
\begin{proof}
See Appendix~\ref{appendix_algorithm}.
\end{proof}

Since a cotree can be computed from $G$ in $O(\vert V(G)\vert + \vert E(G)\vert)$
time~\cite{corneil1985linear}, the overall cost of obtaining a uniqueness
set from the graph itself is linear in the size of the graph. This should be
contrasted with methods for general graphs, which require the extremal
eigenpairs of $\mathbf{L}_G$, repeated matrix--vector products with spectral
proxies~\cite{anis2016efficient}, or polynomial approximations of localized
graph filters~\cite{sakiyama_ortega}.

For two distinguished subfamilies of cographs the characterization collapses to
a closed form. The first is the family of complete multipartite graphs, for
which we describe \emph{all} minimal uniqueness sets.

\begin{theorem}[Complete multipartite graphs]\label{theorem_multipartteuniq}
Let $M$ be the complete multipartite graph of Definition~\ref{def_multipartite},
with parts $V_1,\dots,V_q$ of sizes $n_1\leq\dots\leq n_q$ and
$n=\sum_{i} n_i$. For $\omega \geq 0$ put
\begin{equation}\label{eq_activeparts}
R(\omega) := \{\, i \in [q] \;:\; n_i \geq n-\omega \,\},
\end{equation}
which is an up-set of $[q]$ for the ordering of the parts. Then:
\begin{enumerate}
\item if $\omega \geq n$, the unique minimal uniqueness set of
      $\PW_{\omega}(M)$ is $V(M)$;
\item if $\omega < n$, then
      $\dim\PW_{\omega}(M) = 1+\sum_{i \in R(\omega)}(n_i-1)$, and
      $S \subseteq V(M)$ is a minimal uniqueness set of $\PW_{\omega}(M)$ if and
      only if
      \begin{equation}\label{eq_multipartite_char}
      \begin{aligned}
      \vert S\vert &= 1+\sum_{i \in R(\omega)}(n_i-1) \quad\text{and}\\
      \vert S \cap V_i\vert &\geq n_i-1 \quad\text{for all } i \in R(\omega).
      \end{aligned}
      \end{equation}
\end{enumerate}
In particular, for $\omega<n$ a minimal uniqueness set omits exactly one vertex
from every part indexed by $R(\omega)$, except possibly one such part, which it
contains entirely. In the latter case it contains no vertex outside the parts
indexed by $R(\omega)$; otherwise it contains exactly one, which may be taken in
any of the remaining parts.
\end{theorem}
\begin{proof}
See Appendix~\ref{appendix_multipartteuniq}.
\end{proof}

When $R(\omega)=\emptyset$, that is $0\le\omega<n-n_q$,
\eqref{eq_multipartite_char} reduces to $\vert S\vert=1$: any single vertex is a
minimal uniqueness set. The formulation through the set $R(\omega)$ covers
all bandwidths at once and remains valid when several parts have the same size.

The second subfamily is that of threshold graphs, for which the lowest-degree
vertices always work.

\begin{theorem}[Threshold graphs]\label{theorem:thrgrpsuniq}
Let $G$ be a threshold graph on $n$ vertices, let $\omega \geq 0$ and let
$q := \dim \PW_{\omega}(G)$. Order the vertices so that
$d(u_1) \leq d(u_2) \leq \dots \leq d(u_n)$. Then $\{u_1,\dots,u_q\}$ is a
minimal uniqueness set of $\PW_{\omega}(G)$, and this holds for every way of
breaking ties among vertices of equal degree.
\end{theorem}
\begin{proof}
See Appendix~\ref{appendix:proofthrgrpsuniq}.
\end{proof}

Theorem~\ref{theorem:thrgrpsuniq} is as simple a rule as one could hope for:
sample where the graph is sparsest. It does not contradict
Example~\ref{example_counterexample}, whose graph is a threshold graph: the
theorem orders the vertices by degree, but it does not compare their degrees with
$\omega$. The rule is however special to threshold graphs
and does not extend to cographs in general. Take
$G = K_2 \cup K_2 \cup K_1$ and $\omega = 0$; then $q = \dim\PW_0(G) = 3$, the
degree sequence is $(0,1,1,1,1)$, and the three vertices of lowest degree are
the isolated vertex together with any two of the remaining four. Choosing both
endpoints of the same edge yields a set that misses a connected component
entirely and is therefore not a uniqueness set, whereas choosing one endpoint
from each edge yields one. What makes threshold graphs special is that their
cotrees are caterpillars: at every internal node one of the two branches is a
single vertex, so that the degree order and the order in which the branches are
visited agree. This is the mechanism exploited in
Appendix~\ref{appendix:proofthrgrpsuniq}.

\section{Uniqueness sets of cographs}\label{sec_uniqcographs}

This section develops the machinery behind
Theorem~\ref{theorem_cotree_characterization}. We first isolate the two ways in
which a subspace can decompose along a bipartition of the vertex set, and
determine the minimal uniqueness sets in each case. We then show that unions and
joins always produce one of these two forms, which gives the recursion, and
finally we record the corresponding statement for complements.

\subsection{Two decompositions and their uniqueness sets}

Throughout this subsection $V_1,V_2$ are disjoint finite sets,
$n_i := \vert V_i\vert$, and $A_i \subseteq \R^{V_i}$ is a subspace containing
the constants, written as
\begin{equation}\label{eq_AiBi}
A_i \;=\; \spn\{\mathbf{1}_{n_i}\} \oplus B_i ,
\qquad B_i := A_i \cap \mathbf{1}_{n_i}^{\perp}.
\end{equation}
For $S \subseteq V_1\cup V_2$ we write $S_i := S\cap V_i$.

\begin{lemma}[Split sum]\label{lemma_splitsum}
Let $U_i \subseteq \R^{V_i}$ be arbitrary subspaces and let
$U := \{\boldsymbol{g}_1\oplus\boldsymbol{g}_2 : \boldsymbol{g}_i\in U_i\}$.
Then $S$ is a minimal uniqueness set for $U$ if and only if $S_i$ is a minimal
uniqueness set for $U_i$ for $i=1,2$. The lemma applies in particular with
$U_i = A_i$ and with $U_i = B_i$.
\end{lemma}
\begin{proof}
See Appendix~\ref{appendix_splitglued}.
\end{proof}

\begin{lemma}[Glued sum]\label{lemma_gluedsum}
Let $\alpha_1,\alpha_2$ be nonzero reals and let
\begin{equation}\label{eq_gluedsum}
U \;:=\; \{\boldsymbol{g}_1\oplus\boldsymbol{g}_2 \;:\;
\boldsymbol{g}_i \in A_i, \;
\alpha_1\overline{\boldsymbol{g}}_1 = \alpha_2\overline{\boldsymbol{g}}_2 \}.
\end{equation}
Then $\dim U = \dim A_1 + \dim A_2 - 1$, and $S$ is a minimal uniqueness set for
$U$ if and only if, for some $i \in \{1,2\}$, $S_i$ is a minimal uniqueness set
for $A_i$ and $S_{3-i}$ is a minimal uniqueness set for $B_{3-i}$.
\end{lemma}
\begin{proof}
See Appendix~\ref{appendix_splitglued}.
\end{proof}

The two lemmas differ by exactly one sample, and the extra sample of
Lemma~\ref{lemma_gluedsum} may be taken on either side. This is the token of
Definition~\ref{def_admissible}.

\subsection{Unions and joins}

We now show that the Paley--Wiener spaces of a union or a join always take one
of the two forms above. Recall from Definition~\ref{def_bookkeeping} the
critical value $\crit(c)$ and the gain $\gain(c)$; for a union $\crit=0$ and for
a join $\crit=n_{c}$.

\begin{lemma}[Decomposition lemma]\label{lemma_decomposition}
Let $G_1,G_2$ be graphs on disjoint vertex sets $V_1,V_2$ with $n_i=\vert V_i\vert$
and $n = n_1+n_2$. Let $\ast \in \{\cup,\vee\}$, put $G := G_1 \ast G_2$, let
$\omega\in\R$ and set
\begin{equation}\label{eq_localbw}
\omega_i := \begin{cases}\omega & \text{if } \ast = \cup,\\
\omega - n_{3-i} & \text{if } \ast = \vee,\end{cases}
\qquad
\crit := \begin{cases} 0 & \text{if } \ast=\cup,\\ n & \text{if } \ast=\vee,\end{cases}
\end{equation}
and $\gain := \mathbf{1}[\omega\geq\crit]$. Write
$A_i := \PWh_{\omega_i}(G_i)$ and $B_i := \PWz_{\omega_i}(G_i)$, so that
$A_i = \spn\{\mathbf{1}_{n_i}\}\oplus B_i$ as in~\eqref{eq_AiBi}. Then:
\begin{enumerate}
\item if $\gain = 0$,
      \begin{align}
      \PWh_{\omega}(G) &= \{\boldsymbol{g}_1\oplus\boldsymbol{g}_2 :
        \boldsymbol{g}_i\in A_i,\ \overline{\boldsymbol{g}}_1=\overline{\boldsymbol{g}}_2\},
        \label{eq_dec_a}\\
      \PWz_{\omega}(G) &= \{\boldsymbol{a}_1\oplus\boldsymbol{a}_2 :
        \boldsymbol{a}_i\in B_i\};\label{eq_dec_b}
      \end{align}
\item if $\gain = 1$,
      \begin{align}
      \PWh_{\omega}(G) &= \{\boldsymbol{g}_1\oplus\boldsymbol{g}_2 :
        \boldsymbol{g}_i\in A_i\},\label{eq_dec_c}\\
      \PWz_{\omega}(G) &= \{\boldsymbol{g}_1\oplus\boldsymbol{g}_2 :
        \boldsymbol{g}_i\in A_i,\
        n_1\overline{\boldsymbol{g}}_1 + n_2\overline{\boldsymbol{g}}_2 = 0\}.
        \label{eq_dec_d}
      \end{align}
\end{enumerate}
\end{lemma}
\begin{proof}
See Appendix~\ref{appendix_decomposition}.
\end{proof}

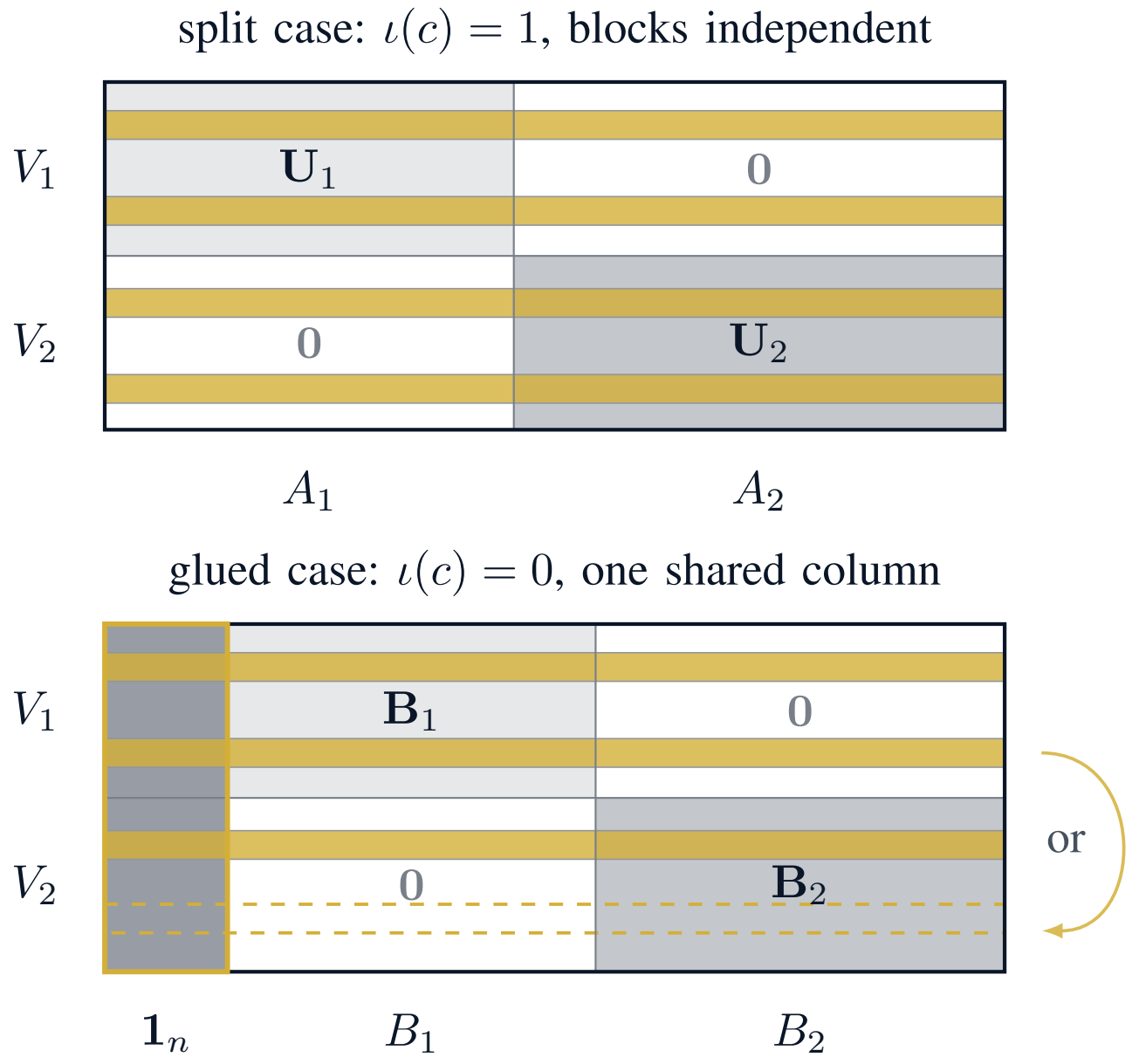
\begin{figure}[t]
	\centering
\begin{tikzpicture}[scale=1.55,
    bl/.style   = {draw=aspnavy!55, line width=0.4pt},
    nblk/.style = {fill=aspnavy!10},
    gblk/.style = {fill=aspnavy!24},
    sblk/.style = {fill=aspnavy!42},
    band/.style = {fill=aspgold, fill opacity=0.80},
    bandr/.style= {draw=aspnavy!45, line width=0.3pt},
    frame/.style= {draw=aspnavy, line width=0.8pt},
    lb/.style   = {font=\normalsize, text=aspnavy, inner sep=1.5pt},
    hd/.style   = {font=\normalsize, text=aspnavy, inner sep=1pt},
    zl/.style   = {font=\normalsize, text=aspnavy!55, inner sep=0pt}]

\begin{scope}[yshift=2.85cm]
  \node[hd] at (2.20,1.95) {split case: $\gain(c)=1$, blocks independent};
  \fill[nblk] (0.00,0.85) rectangle (2.00,1.70);
  \fill[gblk] (2.00,0.00) rectangle (4.40,0.85);
  \filldraw[band, bandr] (0,1.42) rectangle (4.40,1.56);
  \filldraw[band, bandr] (0,1.00) rectangle (4.40,1.14);
  \filldraw[band, bandr] (0,0.55) rectangle (4.40,0.69);
  \filldraw[band, bandr] (0,0.13) rectangle (4.40,0.27);
  \draw[bl] (0,0.85)--(4.40,0.85);
  \draw[bl] (2.00,0)--(2.00,1.70);
  \draw[frame] (0,0) rectangle (4.40,1.70);
  \node[lb] at (1.00,1.275) {$\mathbf{U}_1$};
  \node[lb] at (3.20,0.425) {$\mathbf{U}_2$};
  \node[zl] at (3.20,1.275) {$\mathbf{0}$};
  \node[zl] at (1.00,0.425) {$\mathbf{0}$};
  \node[lb] at (-0.34,1.275) {$V_1$};
  \node[lb] at (-0.34,0.425) {$V_2$};
  \node[lb] at (1.00,-0.30) {$A_1$};
  \node[lb] at (3.20,-0.30) {$A_2$};
\end{scope}

\begin{scope}[yshift=0.2cm]
  \node[hd] at (2.20,1.95) {glued case: $\gain(c)=0$, one shared column};
  \fill[sblk] (0.00,0.00) rectangle (0.60,1.70);
  \fill[nblk] (0.60,0.85) rectangle (2.40,1.70);
  \fill[gblk] (2.40,0.00) rectangle (4.40,0.85);
  \filldraw[band, bandr] (0,1.42) rectangle (4.40,1.56);
  \filldraw[band, bandr] (0,1.00) rectangle (4.40,1.14);
  \filldraw[band, bandr] (0,0.55) rectangle (4.40,0.69);
  \draw[aspgold, dashed, line width=0.7pt] (0,0.19) rectangle (4.40,0.33);
  \draw[bl] (0,0.85)--(4.40,0.85);
  \draw[bl] (0.60,0)--(0.60,1.70);
  \draw[bl] (2.40,0)--(2.40,1.70);
  \draw[frame] (0,0) rectangle (4.40,1.70);
  \draw[aspgold, line width=1.1pt] (0.00,0.00) rectangle (0.60,1.70);
  \node[lb] at (1.50,1.275) {$\mathbf{B}_1$};
  \node[lb] at (3.40,0.425) {$\mathbf{B}_2$};
  \node[zl] at (3.40,1.275) {$\mathbf{0}$};
  \node[zl] at (1.50,0.425) {$\mathbf{0}$};
  \node[lb] at (-0.34,1.275) {$V_1$};
  \node[lb] at (-0.34,0.425) {$V_2$};
  \node[lb, text=aspnavy] at (0.30,-0.30) {$\mathbf{1}_n$};
  \node[lb] at (1.50,-0.30) {$B_1$};
  \node[lb] at (3.40,-0.30) {$B_2$};
  \draw[aspgold!85, line width=0.7pt, -{Latex[length=1.6mm]}]
       (4.58,1.07) .. controls (5.10,1.07) and (5.10,0.20) .. (4.58,0.20);
  \node[hd, text=aspnavy!75] at (4.7,0.635) {or};
\end{scope}
\end{tikzpicture}
	\caption{Structure of the eigenvector matrix at a cotree node. Top: the
	split case $\gain(c)=1$ of Lemma~\ref{lemma_decomposition}, in which the
	sampled submatrix is block diagonal and its determinant factorizes. Bottom:
	the glued case $\gain(c)=0$, in which the two blocks share one column and one
	extra sample must be drawn from one of the two branches. Rows selected by the
	sampling set are highlighted.}
	\label{fig_unijointoperpw}
\end{figure}

Figure~\ref{fig_unijointoperpw} shows the effect of the two cases on the matrix
whose columns span the space and whose rows are indexed by the vertices.
Lemma~\ref{lemma_decomposition} is the technical heart of the paper and deserves
comment. It treats unions and joins by a single statement: the only difference
between the two operations is the value of the critical threshold, $0$ for a
union and $n$ for a join, and the way the bandwidth is passed to the children,
unchanged for a union and reduced by the size of the sibling for a join. The
mechanism behind the dichotomy is the same in both cases. The eigenvectors of
$G$ that are not inherited from $G_1$ and $G_2$ span the two-dimensional space
$\spn\{\mathbf{1}_{V_1}\oplus\mathbf{0},\,\mathbf{0}\oplus\mathbf{1}_{V_2}\}$;
one of its two directions is the global constant $\mathbf{1}_n$, always present,
and the other is
$-n_2\mathbf{1}_{V_1}\oplus n_1\mathbf{1}_{V_2}$, whose Laplacian eigenvalue is
$0$ for a union and $n$ for a join. Whether that second direction is retained at
bandwidth $\omega$ is exactly the event $\omega\geq\crit$, and it decides
between the split form and the glued form.

Combining Lemma~\ref{lemma_decomposition} with Lemmas~\ref{lemma_splitsum}
and~\ref{lemma_gluedsum} gives the one-step recursion.

\begin{proposition}[One-step recursion]\label{prop_onestep}
With the notation of Lemma~\ref{lemma_decomposition}, let
$S \subseteq V_1 \cup V_2$ and $S_i = S\cap V_i$. Let $m$ denote the number of
indices $i\in\{1,2\}$ such that $S_i$ is required to be a minimal uniqueness set
for $\PWh_{\omega_i}(G_i)$ rather than for $\PWz_{\omega_i}(G_i)$. Then:
\begin{enumerate}
\item $S$ is a minimal uniqueness set for $\PWh_{\omega}(G)$ if and only if
      it decomposes in this way with $m = 1+\gain$;
\item $S$ is a minimal uniqueness set for $\PWz_{\omega}(G)$ if and only if
      it decomposes in this way with $m = \gain$;
\end{enumerate}
and when $m=1$ either choice of the index $i$ is allowed.
\end{proposition}
\begin{proof}
See Appendix~\ref{appendix_decomposition}.
\end{proof}

Proposition~\ref{prop_onestep} is exactly the balance
equation~\eqref{eq_tokenbalance}: assigning the label $\tP$ to a child means
asking it for a minimal uniqueness set of its \emph{extended} space, and the
label $\tZ$ means asking it for one of its \emph{modified} space. Iterating the
proposition from the root down to the leaves, and observing that for a single
vertex $v$ one has $\dim\PWh_{\bw(v)}(\{v\}) = 1$ and
$\dim\PWz_{\bw(v)}(\{v\}) = 0$ for every value of $\bw(v)$, proves
Theorem~\ref{theorem_cotree_characterization}. The details are in
Appendix~\ref{appendix_cotree_characterization}.

The recursion has an equivalent form that only counts samples and does not refer
to a labeling. It says that a set of the right size is a minimal uniqueness set
exactly when the number of samples that it places below each cotree node takes one
of two consecutive values.

\begin{proposition}[Node balance]\label{prop_nodebalance}
Let $G$ be a cograph with full cotree $T$, let $\omega\in\R$, and let
$S\subseteq V(G)$ satisfy $\vert S\vert = \dim\PWh_{\omega}(G)$. Then $S$ is a
minimal uniqueness set of $\PWh_{\omega}(G)$ if and only if, for every node $c$
of $T$,
\begin{equation}\label{eq_nodebalance}
\dim \PWz_{\bw(c)}(G_c) \;\leq\;
\vert S \cap V(G_c)\vert \;\leq\;
\dim \PWz_{\bw(c)}(G_c) + 1 .
\end{equation}
In that case there is exactly one admissible labeling $\tau$ with $S=S(\tau)$,
namely the one for which $\tau(c)=\tP$ if and only if the upper bound
in~\eqref{eq_nodebalance} is attained.
\end{proposition}
\begin{proof}
See Appendix~\ref{appendix_corollaries}.
\end{proof}

Proposition~\ref{prop_nodebalance} has two consequences. First, the admissible
labelings of $T$ are in bijection with the minimal uniqueness sets of
$\PWh_{\omega}(G)$. Second, it provides a certificate for a given set of vertices:
by Lemma~\ref{lemma_decomposition}, $\dim\PWz_{\bw(c)}(G_c)$ is the sum of the
gains of the internal nodes of the subtree rooted at $c$, $c$ included, so all the
bounds in~\eqref{eq_nodebalance} and all the counts $\vert S\cap V(G_c)\vert$ are
obtained in one bottom-up traversal of $T$. Whether a given set is a minimal
uniqueness set can thus be decided with $O(\vert V(G)\vert)$ operations and
without spectral information.

\subsection{Complements}

For completeness we record how the spaces of Definition~\ref{DPW} behave under
complementation. This is what allows a cotree written with unions and complements
to be used in place of one written with unions and joins.

\begin{lemma}[see e.g.~{\cite[Section 1.3.2]{brouwer2011spectra}}]
\label{lemma_compltGLaplacian}
Let $G$ be a graph on $n$ vertices with Laplacian eigenvalues
$0=\lambda_{1}\leq \lambda_{2}\leq\ldots\leq\lambda_{n}$ and associated
orthogonal eigenvectors
$\mathbf{1}_{n}=\boldsymbol{w}_{1},\boldsymbol{w}_{2},\ldots,\boldsymbol{w}_{n}$.
Then $G^{c}$ has Laplacian eigenvalues
$0,\,n-\lambda_{n},\,\ldots,\,n-\lambda_{2}$, with the same eigenvectors: the
eigenvector of $G^{c}$ associated with $n-\lambda_{i}$ is $\boldsymbol{w}_{i}$
for $i\geq 2$, and $\mathbf{1}_n$ is associated with $0$.
\end{lemma}

\begin{theorem}\label{theorem_usetscomplt}
Let $G$ be a graph on $n$ vertices and let $0 \leq \omega \leq n$. Then
\begin{multline}\label{eq_complementid}
\PWz_{\,n-\omega}(G^{c}) \;=\; \CPW_{\omega}(G)
\quad\text{and}\\
\PWz_{\,\omega}(G) \;=\; \CPW_{\,n-\omega}(G^{c}),
\end{multline}
and consequently $S$ is a minimal uniqueness set of $\PWz_{n-\omega}(G^{c})$ if
and only if it is one of $\CPW_{\omega}(G)$.
\end{theorem}
\begin{proof}
See Appendix~\ref{appendix_theorem_usetscomplt}.
\end{proof}

\begin{figure}
	\centering
    \setlength{\abovecaptionskip}{0pt}
\begin{tikzpicture}[scale=1.27,
    ax/.style   = {aspnavy, line width=0.7pt, -{Latex[length=1.5mm]}},
    tk/.style   = {aspnavy, line width=0.7pt},
    dot/.style  = {circle, fill=aspnavy, draw=aspnavy, inner sep=0pt, minimum size=3.4pt},
    odot/.style = {circle, fill=white, draw=aspnavy!60, line width=0.5pt,
                   inner sep=0pt, minimum size=3.6pt},
    keep/.style = {aspgold, line width=0.9pt},
    drop/.style = {aspnavy!30, line width=0.6pt},
    shd/.style  = {fill=aspgold!30},
    cut/.style  = {aspgold, line width=0.8pt, dashed},
    wl/.style   = {font=\normalsize, text=aspnavy, inner sep=1.5pt},
    gl/.style   = {font=\normalsize, text=aspnavy!65, inner sep=1.5pt},
    rl/.style   = {font=\normalsize, text=aspnavy, inner sep=1.5pt}]

\fill[shd] (2.33,2.14) rectangle (5.62,2.46);   
\fill[shd] (0.25,0.14) rectangle (3.27,0.46);   

\draw[drop] (0.93,2.10) -- (4.67,0.50);
\draw[drop] (1.87,2.10) -- (3.73,0.50);
\draw[keep] (2.80,2.10) -- (2.80,0.50);
\draw[keep] (4.20,2.10) -- (1.40,0.50);
\draw[keep] (5.13,2.10) -- (0.47,0.50);
\draw[drop] (0.00,2.10) -- (0.00,0.50);

\draw[ax] (-0.30,2.30) -- (6.00,2.30);
\node[wl] at (6.32,2.30) {$\mathbf{L}_{G}$};
\foreach \x/\n in {0.00/{\mathbf{1}_n},0.93/{w_2},1.87/{w_3},2.80/{w_4},4.20/{w_5},5.13/{w_6}}{
  \draw[tk] (\x,2.22)--(\x,2.38);
  \node[dot] at (\x,2.30) {};
  \node[wl] at (\x,2.60) {$\n$};}
\draw[cut] (2.33,1.96) -- (2.33,2.66);
\node[wl, text=aspgold!80!black] at (2.33,2.86) {$\omega$};
\node[rl] at (4.12,3.16) {$\CPW_{\omega}(G)$};

\draw[ax] (-0.30,0.30) -- (6.00,0.30);
\node[wl] at (6.32,0.30) {$\mathbf{L}_{G^{c}}$};
\foreach \x/\n in {0.47/{w_6},1.40/{w_5},2.80/{w_4},3.73/{w_3},4.67/{w_2}}{
  \draw[tk] (\x,0.22)--(\x,0.38);
  \node[dot] at (\x,0.30) {};
  \node[wl] at (\x,0.00) {$\n$};}
\draw[tk, aspnavy!60] (0.00,0.22)--(0.00,0.38);
\node[odot] at (0.00,0.30) {};
\node[gl] at (0.00,0.00) {$\mathbf{1}_n$};
\draw[cut] (3.27,-0.06) -- (3.27,0.64);
\node[wl, text=aspgold!80!black] at (3.27,-0.26) {$n-\omega$};
\node[rl] at (1.42,-0.62) {$\PWz_{\,n-\omega}(G^{c})$};

\node[gl, fill=white, inner sep=1.6pt] at (5.05,1.30) {$\lambda_i\mapsto n-\lambda_i$};
\end{tikzpicture}
	\caption{The correspondence of Theorem~\ref{theorem_usetscomplt} between the
	modified Paley--Wiener space of the complement graph and the complementary
	Paley--Wiener space of the graph.}
	\label{fig_complementPW}
\end{figure}
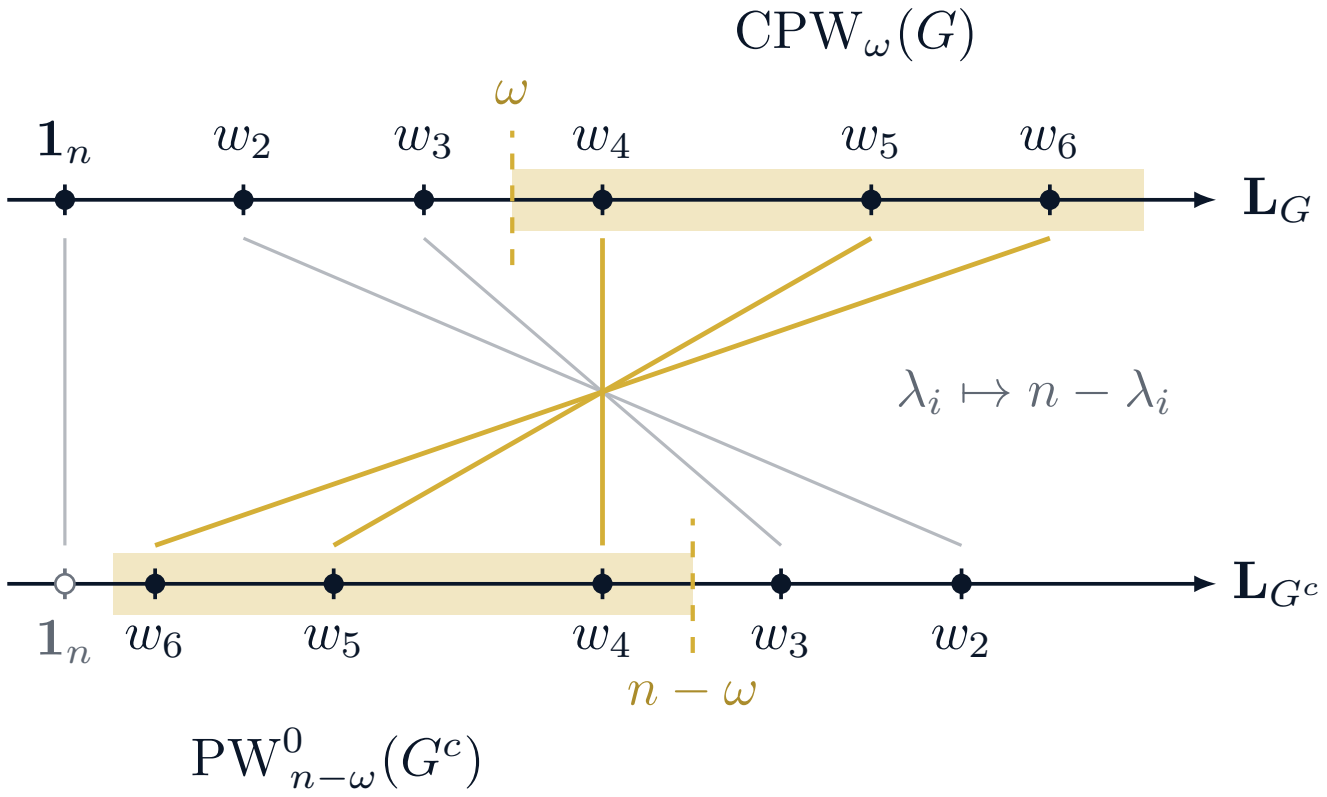

The correspondence is depicted in Fig.~\ref{fig_complementPW}. Note
that~\eqref{eq_complementid} is an equality of spaces, not merely of dimensions.
The constant $\mathbf{1}_n$ belongs to neither side: it is excluded from
$\CPW_{\omega}(G)$ by the condition $i\geq2$ in~\eqref{eq_defCPW}, and from
$\PWz_{n-\omega}(G^{c})$ because $\PWz$ is by definition orthogonal to the
constants. The restriction $0\leq\omega\leq n$ guarantees that the bandwidth
$n-\omega$ on the complement side is itself nonnegative and does not exceed $n$.

\subsection{The algorithm}

Algorithm~\ref{alg_coguniqsets} implements
Theorem~\ref{theorem_cotree_characterization} directly. It performs one
traversal to compute $n_c$ bottom-up, and a second, top-down traversal that
propagates the bandwidth and the label simultaneously. Whenever a node has one
token to pass on, the choice is free; making it deterministically --- for
instance always preferring the child of smaller size --- returns one minimal
uniqueness set, while enumerating the choices returns all of them.

\begin{algorithm}
\caption{Minimal uniqueness set of $\PWh_{\omega}(G)$ for a cograph $G$}
\label{alg_coguniqsets}
\begin{algorithmic}[1]
\renewcommand{\algorithmicrequire}{\textbf{Input:}}
\renewcommand{\algorithmicensure}{\textbf{Output:}}
\REQUIRE A full cotree $T$ of the cograph $G$; a bandwidth $\omega \in \R$.
\ENSURE A minimal uniqueness set $\mathcal{U}$ of $\PWh_{\omega}(G)$.
\STATE $\mathcal{U} \leftarrow \emptyset$
\STATE compute $n_c$ for every node $c$ by one bottom-up traversal of $T$
\STATE $\bw(\text{root}) \leftarrow \omega$; \; $\tau(\text{root}) \leftarrow \tP$
\FOR{each internal node $c$ in top-down (preorder) traversal of $T$, with children $c_1,c_2$}
    \IF{$c$ is a union node}
        \STATE $\bw(c_1) \leftarrow \bw(c)$; \; $\bw(c_2) \leftarrow \bw(c)$; \; $\crit \leftarrow 0$
    \ELSE
        \STATE $\bw(c_1) \leftarrow \bw(c) - n_{c_2}$; \; $\bw(c_2) \leftarrow \bw(c) - n_{c_1}$; \; $\crit \leftarrow n_c$
    \ENDIF
    \STATE $\gain \leftarrow 1$ if $\bw(c) \geq \crit$, else $\gain \leftarrow 0$
    \STATE $t \leftarrow \mathbf{1}[\tau(c) = \tP] + \gain$ \quad \COMMENT{tokens to distribute, $t\in\{0,1,2\}$}
    \IF{$t = 2$}
        \STATE $\tau(c_1) \leftarrow \tP$; \; $\tau(c_2) \leftarrow \tP$
    \ELSIF{$t = 1$}
        \STATE pick $j \in \{1,2\}$ \quad \COMMENT{free choice; e.g.\ $j = \argmin_i n_{c_i}$}
        \STATE $\tau(c_j) \leftarrow \tP$; \; $\tau(c_{3-j}) \leftarrow \tZ$
    \ELSE
        \STATE $\tau(c_1) \leftarrow \tZ$; \; $\tau(c_2) \leftarrow \tZ$
    \ENDIF
\ENDFOR
\FOR{each leaf $v$ of $T$}
    \IF{$\tau(v) = \tP$}
        \STATE $\mathcal{U} \leftarrow \mathcal{U} \cup \{v\}$
    \ENDIF
\ENDFOR
\RETURN $\mathcal{U}$
\end{algorithmic}
\end{algorithm}

\begin{figure}
	\centering
    \setlength{\abovecaptionskip}{0pt}
\begin{tikzpicture}[scale=1.3,
    un/.style  = {circle, draw=aspnavy, fill=white,      line width=0.6pt,
                  inner sep=0pt, minimum size=5.2mm, font=\normalsize, text=aspnavy},
    jn/.style  = {circle, draw=aspnavy, fill=aspgold!45, line width=0.6pt,
                  inner sep=0pt, minimum size=5.2mm, font=\normalsize, text=aspnavy},
    ring/.style= {draw=aspgold, line width=1.0pt},
    vtx/.style = {circle, fill=aspnavy, draw=aspnavy, inner sep=0pt, minimum size=3.6pt},
    sel/.style = {circle, fill=aspgold, draw=aspnavy, line width=0.6pt,
                  inner sep=0pt, minimum size=5.2pt},
    tok/.style = {aspgold, line width=1.4pt},          
    edg/.style = {aspnavy!45, line width=0.6pt},       
    nl/.style  = {font=\normalsize, text=aspnavy!70, inner sep=1.5pt},
    pl/.style  = {font=\normalsize, text=aspgold!75!black, inner sep=1.5pt},
    vl/.style  = {font=\normalsize, text=aspnavy, inner sep=1.5pt},
    bl/.style  = {font=\normalsize, text=aspnavy!65, inner sep=1.5pt}]

\node[vtx] (v3) at (1.30,0) {};   \node[vl] at (1.30,-0.28) {$v_3$};
\node[vtx] (v4) at (1.90,0) {};   \node[vl] at (1.90,-0.28) {$v_4$};
\node[sel] (v1) at (0.00,0) {};   \node[vl] at (0.00,-0.28) {$v_1$};
\node[sel] (v2) at (0.60,0) {};   \node[vl] at (0.60,-0.28) {$v_2$};
\node[sel] (v5) at (3.00,0) {};   \node[vl] at (3.00,-0.28) {$v_5$};

\node[un] (B) at (0.30,0.85) {$\cup$};
\node[jn] (C) at (1.60,0.85) {$\vee$};
\node[un] (A) at (0.95,1.70) {$\cup$};
\node[jn] (R) at (1.95,2.55) {$\vee$};

\draw[tok] (B)--(v1);   \draw[tok] (B)--(v2);
\draw[edg] (C)--(v3);   \draw[edg] (C)--(v4);
\draw[tok] (A)--(B);    \draw[edg] (A)--(C);
\draw[edg] (R)--(A);    \draw[tok] (R)--(v5);
\draw[edg] (R)--(1.95,3.05);
\node[bl] at (2.32,3.02) {$\omega=2$};

\draw[ring] (R) circle (3.5mm);
\draw[ring] (B) circle (3.5mm);

\node[nl] at (2.42,2.66) {$R$};
\node[nl] at (0.58,1.94) {$A$};
\node[nl] at (-0.10,1.22) {$B$};
\node[nl] at (1.99,1.08) {$C$};
\node[pl] at (1.44,1.74) {$+1$};
\node[pl] at (0.84,0.85) {$+1$};

\node[bl] at (1.3,-0.9) {$\bw(v)$};
\foreach \x/\t in {0.00/1, 0.60/1, 1.30/0, 1.90/0, 3.00/{-2}}
  \node[bl] at (\x,-0.6) {$\t$};

\node[anchor=north west, inner sep=0pt] at (3.62,3.05) {%
  \footnotesize
  \setlength{\tabcolsep}{3.3pt}\renewcommand{\arraystretch}{1.2}
  \color{aspnavy}
  \begin{tabular}{@{}ccccc@{}}
    \multicolumn{5}{@{}l@{}}{\scriptsize\itshape trace of Algorithm~\ref{alg_coguniqsets}}\\[1pt]
    \hline\rule{0pt}{2.2ex}%
    $c$ & $\bw(c)$ & $\crit(c)$ & $\gain(c)$ & $\tau(c)$\\[1pt]
    \hline\rule{0pt}{2.2ex}%
    $R$ & $2$ & $5$ & $0$ & $\tP$\\
    $A$ & $1$ & $0$ & $1$ & $\tZ$\\
    $B$ & $1$ & $0$ & $1$ & $\tP$\\
    $C$ & $1$ & $2$ & $0$ & $\tZ$\\[1pt]
    \hline
  \end{tabular}};
\node[bl, font=\scriptsize, anchor=north west, text width=3.55cm, align=left] at (3.62,0.6) {%
  $\dim\PW_{\omega}(G)=1+\sum_c\gain(c)=3$. This run returns
  $S=\{v_1,v_2,v_5\}$.};
\node[bl, font=\scriptsize, anchor=north west, text width=3.55cm, align=left, text=aspgold!70!black]
  at (3.62,-0.55) {Note $\bw(v_5)<0$, yet $v_5\in S$: cf.\ Example~\ref{example_counterexample}.};

  %
\end{tikzpicture}
	\caption{Propagation of the bandwidth and of the labels through the cotree of
	a cograph built from unions and joins, as carried out by
	Algorithm~\ref{alg_coguniqsets}. At each node the bandwidth is compared with
	the critical value $\crit(c)$ of~\eqref{eq_crit}; the resulting gain
	$\gain(c)$ determines how many tokens are passed to the children.}
	\label{fig_BWcotreeUJ}
\end{figure}

\begin{figure}
	\centering
     \setlength{\abovecaptionskip}{0pt}
\begin{tikzpicture}[scale=1.3,
    un/.style  = {circle, draw=aspnavy, fill=white,      line width=0.6pt,
                  inner sep=0pt, minimum size=5.0mm, font=\normalsize, text=aspnavy},
    jn/.style  = {circle, draw=aspnavy, fill=aspgold!45, line width=0.6pt,
                  inner sep=0pt, minimum size=5.0mm, font=\normalsize, text=aspnavy},
    gbx/.style = {rounded corners=2pt, draw=aspnavy, fill=aspnavy!8, line width=0.6pt,
                  inner sep=2pt, minimum width=6.8mm, minimum height=4.6mm,
                  font=\normalsize, text=aspnavy},
    edg/.style = {aspnavy, line width=0.6pt},
    cbadge/.style = {circle, fill=aspgold, draw=aspnavy!70, line width=0.4pt,
                  inner sep=0pt, minimum size=3.2mm, font=\normalsize, text=aspnavy},
    an/.style  = {font=\normalsize, text=aspnavy!70, inner sep=1.5pt},
    bw/.style  = {font=\normalsize, text=aspgold!72!black, inner sep=1.5pt},
    pl/.style  = {font=\normalsize, text=aspnavy}]

\begin{scope}[xshift=0cm]
  \node[gbx] (g1) at (0.00,0.00) {$G_1$};
  \node[gbx] (g2) at (1.05,0.00) {$G_2$};
  \node[gbx] (g3) at (2.20,0.95) {$G_3$};
  \node[un]  (u1) at (0.52,0.95) {$\cup$};
  \node[un]  (u0) at (1.20,1.90) {$\cup$};

  \draw[edg] (u1)-- node[cbadge]{$c$} (g1);
  \draw[edg] (u1)--(g2);
  \draw[edg] (u0)-- node[cbadge]{$c$} (u1);
  \draw[edg] (u0)-- node[cbadge]{$c$} (g3);
  \draw[edg] (u0)--(1.20,2.40);

  \node[an, align=left, anchor=north west] at (-0.42,-0.42)
    {$\cup$\,: $\boldsymbol{w}\mapsto\boldsymbol{w}\oplus\mathbf{0}$\\
     $c$\,: $\boldsymbol{w}\mapsto\boldsymbol{w}$, $\lambda\mapsto n_c-\lambda$};
  \node[pl] at (1.05,-1.3) {(a)};
\end{scope}

\begin{scope}[xshift=3.4cm]
  \node[gbx] (h1) at (-0.22,0.00) {$G_1$};
  \node[gbx] (h2) at (1.24,0.00) {$G_2^{c}$};
  \node[gbx] (h3) at (2.45,0.95) {$G_3^{c}$};
  \node[jn]  (j1) at (0.51,0.95) {$\vee$};
  \node[un]  (u2) at (1.35,1.90) {$\cup$};

  \draw[edg] (j1)--(h1) (j1)--(h2);
  \draw[edg] (u2)--(j1) (u2)--(h3);
  \draw[edg] (u2)--(1.35,2.40);

  \node[an] at (-0.22,-0.34) {$n=3$};
  \node[an] at (1.24,-0.34) {$n=2$};
  \node[an] at (2.45,0.61)  {$n=4$};
  \node[an] at (2.12,2.04)  {$\crit=0$};
  \node[an] at (-0.02,1.16)  {$\crit=5$};

  \node[bw] at (-0.22,-0.68) {$\bw=\omega-2$};
  \node[bw] at (1.24,-0.68) {$\bw=\omega-3$};
  \node[bw] at (2.45,0.27)  {$\bw=\omega$};
  \node[bw] at (1.72,2.46)  {$\bw=\omega$};

  \node[pl] at (1.20,-1.3) {(b)};
\end{scope}
\end{tikzpicture}
	\caption{Reduced cotree of the cograph $G=(G_{1}^{c}\cup G_{2})^{c}\cup G_{3}^{c}$
	built from the smaller cographs $G_{1},G_{2},G_{3}$.
	(a) How the eigenvectors of $G$ are obtained from those of $G_{1},G_{2},G_{3}$
	and the transformations involved when moving along the cotree.
	(b) The Paley--Wiener subspaces of $G_{1},G_{2},G_{3}$ involved in the
	calculation of a uniqueness set of $\PW_{\omega}(G)$, and the way the
	bandwidth changes along the cotree.}
	\label{fig_pwtree}
\end{figure}
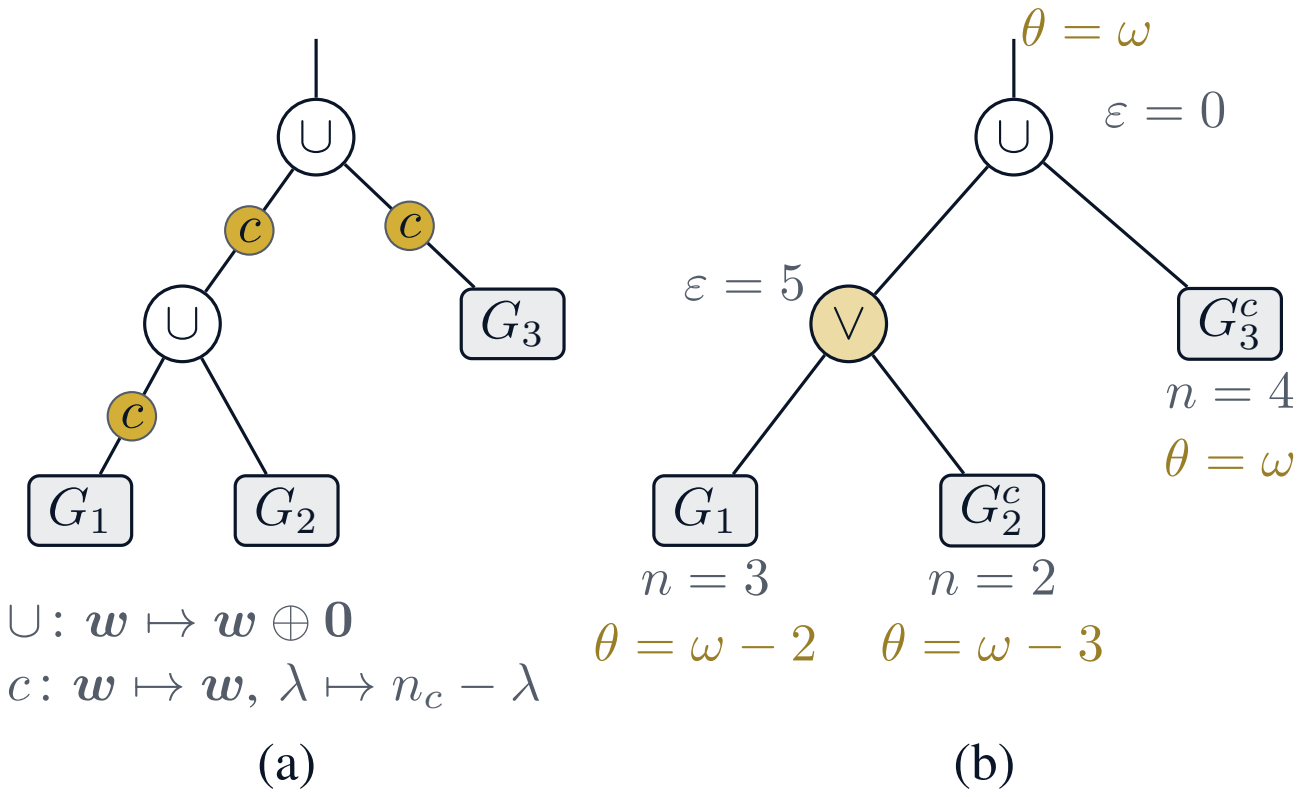

Figure~\ref{fig_BWcotreeUJ} illustrates a run of the algorithm, and
Fig.~\ref{fig_pwtree} shows the corresponding picture when the cotree is
reduced, so that the recursion stops at leaves that are themselves cographs
whose uniqueness sets are known.

\section{Threshold and complete multipartite graphs}\label{sec_threshold}

The cotrees of the two families introduced in Section~\ref{sec_defthreshold}
are special enough that the recursion of
Theorem~\ref{theorem_cotree_characterization} can be unwound in closed form. We
treat them in turn.

\subsection{Uniqueness sets of threshold graphs}

\begin{figure*}
\centering
\setlength{\abovecaptionskip}{0pt}
\begin{tikzpicture}[scale=1.2,
    sp/.style  = {circle, draw=aspnavy, fill=white, line width=0.6pt,
                  inner sep=0pt, minimum size=8.5mm, font=\normalsize, text=aspnavy},
    vtx/.style = {circle, fill=aspnavy, draw=aspnavy, inner sep=0pt, minimum size=3.8pt},
    ar/.style  = {aspnavy, line width=0.6pt, -{Latex[length=1.6mm]}},
    vl/.style  = {font=\normalsize, text=aspnavy, inner sep=2pt},
    bw/.style  = {font=\normalsize, text=aspgold!72!black, inner sep=2pt},
    dts/.style = {font=\normalsize, text=aspnavy},
    lg/.style  = {font=\normalsize, text=aspnavy!75}]

\node[sp]  (s1)  at ( 1.20,1.15) {$x_{1}$};
\node[sp]  (s2)  at ( 3.60,1.15) {$x_{2}$};
\node[sp]  (s3)  at ( 6.00,1.15) {$x_{3}$};
\node[dts] (sd)  at ( 8.40,1.15) {$\cdots$};
\node[sp]  (sm)  at (10.80,1.15) {$x_{n-2}$};
\node[sp]  (sr)  at (13.20,1.15) {$x_{n-1}$};

\node[vtx] (l1)  at ( 0.20,0.00) {}; \node[vl, below=1.5pt] at (l1) {$v_{1}$};
\node[vtx] (l2)  at ( 1.20,0.00) {}; \node[vl, below=1.5pt] at (l2) {$v_{2}$};
\node[vtx] (l3)  at ( 3.60,0.00) {}; \node[vl, below=1.5pt] at (l3) {$v_{3}$};
\node[vtx] (l4)  at ( 6.00,0.00) {}; \node[vl, below=1.5pt] at (l4) {$v_{4}$};
\node[dts] (ld)  at ( 8.40,0.00) {$\cdots$};
\node[vtx] (lm)  at (10.80,0.00) {}; \node[vl, below=1.5pt] at (lm) {$v_{n-1}$};
\node[vtx] (lr)  at (13.20,0.00) {}; \node[vl, below=1.5pt] at (lr) {$v_{n}$};

\node[bw] (om) at (14.50,1.90) {$\omega$};
\draw[ar] (om) -- (sr);

\draw[ar] (s2) -- node[bw, above]{$\Omega_{2\rightarrow 1}$}         (s1);
\draw[ar] (s3) -- node[bw, above]{$\Omega_{3\rightarrow 2}$}         (s2);
\draw[ar] (sd) -- node[bw, above]{$\Omega_{4\rightarrow 3}$}         (s3);
\draw[ar] (sm) -- node[bw, above]{$\Omega_{n-2\rightarrow n-3}$}     (sd);
\draw[ar] (sr) -- node[bw, above]{$\Omega_{n-1\rightarrow n-2}$}     (sm);

\draw[ar] (s1) -- node[bw, left=1pt]{$\bw(v_{1})$} (l1);
\draw[ar] (s1) -- node[bw, right]     {$\bw(v_{2})$} (l2);
\draw[ar] (s2) -- node[bw, right]     {$\bw(v_{3})$} (l3);
\draw[ar] (s3) -- node[bw, right]     {$\bw(v_{4})$} (l4);
\draw[ar] (sm) -- node[bw, right]     {$\bw(v_{n-1})$} (lm);
\draw[ar] (sr) -- node[bw, right]     {$\bw(v_{n})$} (lr);

\node[lg, anchor=west] at (0.00,-0.65)
  {$x_{k}=0$: union node, $\crit(c_{k})=0$;\quad
   $x_{k}=1$: join node, $\crit(c_{k})=k+1$;\quad
   spine node $c_{k}$ carries the vertices $v_{1},\dots,v_{k+1}$.};
\end{tikzpicture}
\caption{Cotree of the threshold graph $G$ generated by the binary sequence
$\{x_{1},x_{2},\ldots,x_{n-1}\}$, showing how the bandwidth of the
Paley--Wiener spaces changes along the cotree. The label
$\Omega_{k+1\rightarrow k}$ is the bandwidth propagated from the spine node
$c_{k+1}$ to the spine node $c_{k}$, and $\bw(v)$ is the bandwidth that reaches
the leaf $v$.}
\label{fig_cotreethG}
\end{figure*}
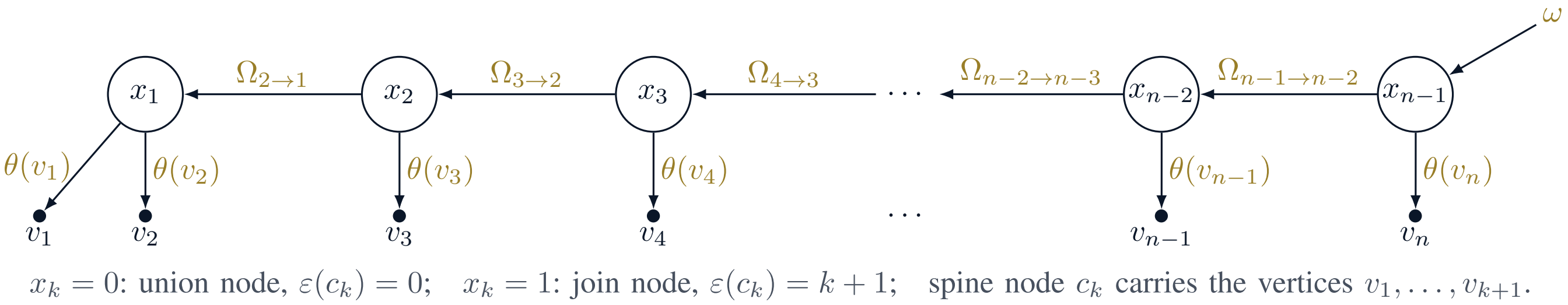

Let $G$ be a threshold graph on $n$ vertices encoded by the binary sequence
$\{x_1,\dots,x_{n-1}\}$ as in Section~\ref{sec_defthreshold}, and let $G_k$ denote
the subgraph induced on $\{v_1,\dots,v_{k+1}\}$, so that $G_0$ is the single
vertex $v_1$ and $G_{n-1}=G$. Then $G_k$ is obtained from $G_{k-1}$ by adding
$v_{k+1}$, by a union if $x_k=0$ and by a join if $x_k=1$. Write $c_k$ for the
cotree node corresponding to step $k$; its children are the leaf $v_{k+1}$ and
the node $c_{k-1}$, where $c_0$ stands for the leaf $v_1$, and $n_{c_k}=k+1$. The cotree is thus a
caterpillar with spine $c_{n-1},c_{n-2},\dots,c_{1}$, illustrated in
Fig.~\ref{fig_cotreethG}.

Since the sibling of the spine at step $k$ is a single vertex, the bandwidth
that reaches $c_{k}$ from $c_{k+1}$ is
\begin{equation}\label{eq_bigOmegabwd}
\Omega_{k+1\rightarrow k} \;=\; \omega - \sum_{j=k+1}^{n-1} x_{j},
\end{equation}
and the bandwidth that reaches the leaf $v_{k+1}$ is
\begin{equation}\label{eq_omegavertex}
\bw(v_{k+1}) \;=\;
\begin{cases}
\;\omega - \sum_{j=k+1}^{n-1}x_{j} & \text{if } x_{k}=0,\\[4pt]
\;\omega - \sum_{j=k+1}^{n-1}x_{j} - k & \text{if } x_{k}=1 .
\end{cases}
\end{equation}
Comparing~\eqref{eq_omegavertex} with the degree of $v_{k+1}$,
\begin{equation}\label{eq_degreevertex}
d(v_{k+1}) \;=\;
\begin{cases}
\;\sum_{j=k+1}^{n-1}x_{j} & \text{if } x_{k}=0,\\[4pt]
\;k+\sum_{j=k+1}^{n-1}x_{j} & \text{if } x_{k}=1,
\end{cases}
\end{equation}
recovers the identity $\bw(v_{k+1})=\omega-d(v_{k+1})$ of
Corollary~\ref{corollary_degree} in this special case. The same computation for
the leaf $v_1$, whose parent is $c_1$, gives
$\bw(v_1)=\omega-\sum_{j\geq1}x_j=\omega-d(v_1)$.

Two structural facts single out threshold graphs, and both follow from the
caterpillar shape of the cotree. Consider the subgraph $G_{k}$. Every later step joins $v_{j+1}$ to all of
$v_1,\dots,v_j$ when $x_j=1$, hence adds the same amount to the degree of each
vertex of $G_k$; consequently the ordering of $V(G_k)$ by degree in $G$ agrees
with the ordering by degree in $G_k$. Moreover, in $G_k$ the vertex $v_{k+1}$ is
isolated when $x_k=0$ and dominating when $x_k=1$, so it has respectively the
smallest and the largest degree in $G_k$. The proof of
Theorem~\ref{theorem:thrgrpsuniq} in
Appendix~\ref{appendix:proofthrgrpsuniq} is an induction on $n$ that uses
exactly these two facts: at a union step the new vertex can always be
sampled, and must be if the bandwidth at that step is nonnegative, and it is the
one of lowest degree; at a join step, unless the bandwidth is large enough to
force the whole vertex set, the new vertex need not be sampled, and it is the one
of highest degree.

\begin{remark}\label{remark_thresholdcount}
Combining Corollary~\ref{corollary_dimension} with~\eqref{eq_bigOmegabwd} gives
the dimension of the Paley--Wiener space of a threshold graph in closed form,
\begin{equation}\label{eq_thresholddim}
\dim \PW_{\omega}(G) \;=\; 1 + \#\bigl\{\,k \in [n-1] \;:\;
\omega \geq d(v_{k+1}) + x_{k} \,\bigr\},
\end{equation}
since $\crit(c_k)=0$ with $\bw(c_k)=\omega-\sum_{j>k}x_j = \omega-d(v_{k+1})$
when $x_k=0$, and $\crit(c_k)=k+1$ with
$\bw(c_k)-\crit(c_k) = \omega-d(v_{k+1})-1$ when $x_k=1$. Thus a union step
contributes a sample as soon as $\omega \geq d(v_{k+1})$, whereas a join step
requires the strictly stronger condition $\omega \geq d(v_{k+1})+1$.
\end{remark}

\subsection{Uniqueness sets of complete multipartite graphs}

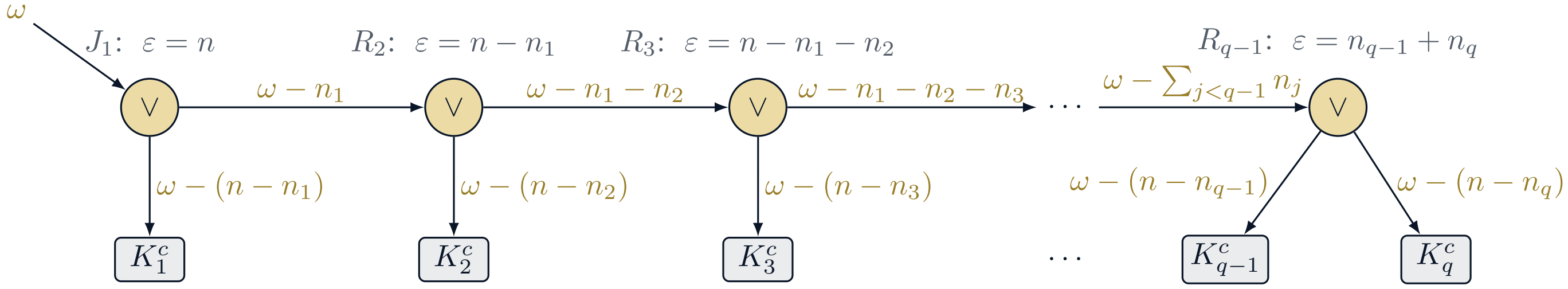
\begin{figure*}
	\centering
    \setlength{\abovecaptionskip}{5pt}
    \begin{tikzpicture}[scale=1.3,
    jn/.style  = {circle, draw=aspnavy, fill=aspgold!45, line width=0.6pt,
                  inner sep=0pt, minimum size=6.6mm, font=\normalsize, text=aspnavy},
    gbx/.style = {rounded corners=2pt, draw=aspnavy, fill=aspnavy!8, line width=0.6pt,
                  inner sep=2.5pt, minimum width=8mm, minimum height=5mm,
                  font=\normalsize, text=aspnavy},
    ar/.style  = {aspnavy, line width=0.6pt, -{Latex[length=1.6mm]}},
    edg/.style = {aspnavy, line width=0.6pt},
    dts/.style = {font=\normalsize, text=aspnavy},
    nl/.style  = {font=\normalsize, text=aspnavy!70, inner sep=1.5pt},
    bw/.style  = {font=\normalsize, text=aspgold!72!black, inner sep=2pt},
    sb/.style  = {font=\normalsize, text=aspgold!72!black, inner sep=1.5pt},
    lg/.style  = {font=\normalsize, text=aspnavy!75}]

\node[jn]  (j1) at ( 1.20,1.35) {$\vee$};
\node[jn]  (r2) at ( 3.90,1.35) {$\vee$};
\node[jn]  (r3) at ( 6.60,1.35) {$\vee$};
\node[dts] (rd) at ( 9.35,1.35) {$\cdots$};
\node[jn]  (rq) at (11.75,1.35) {$\vee$};

\node[nl] at ( 1.20,1.92) {$J_{1}$:\; $\crit=n$};
\node[nl] at ( 3.90,1.92) {$R_{2}$:\; $\crit=n-n_{1}$};
\node[nl] at ( 6.60,1.92) {$R_{3}$:\; $\crit=n-n_{1}-n_{2}$};
\node[nl] at (11.75,1.92) {$R_{q-1}$:\; $\crit=n_{q-1}+n_{q}$};

\node[gbx] (k1) at ( 1.20,0.00) {$K_{1}^{c}$};
\node[gbx] (k2) at ( 3.90,0.00) {$K_{2}^{c}$};
\node[gbx] (k3) at ( 6.60,0.00) {$K_{3}^{c}$};
\node[dts] (kd) at ( 9.35,0.00) {$\cdots$};
\node[gbx] (km) at (10.75,0.00) {$K_{q-1}^{c}$};
\node[gbx] (kq) at (12.62,0.00) {$K_{q}^{c}$};

\node[bw] (om) at (0.02,2.20) {$\omega$};
\draw[ar] (om) -- (j1);

\draw[ar] (j1) -- node[sb, above]{$\omega-n_{1}$}            (r2);
\draw[ar] (r2) -- node[sb, above]{$\omega-n_{1}-n_{2}$}      (r3);
\draw[ar] (r3) -- node[sb, above]{$\omega-n_{1}-n_{2}-n_{3}$}(rd);
\draw[ar] (rd) -- node[sb, above]{$\omega-\sum_{j<q-1}n_{j}$}(rq);

\draw[ar] (j1) -- node[bw, right]{$\omega-(n-n_{1})$} (k1);
\draw[ar] (r2) -- node[bw, right]{$\omega-(n-n_{2})$} (k2);
\draw[ar] (r3) -- node[bw, right]{$\omega-(n-n_{3})$} (k3);
\draw[ar] (rq) -- node[bw, left=2pt]{$\omega-(n-n_{q-1})$} (km);
\draw[ar] (rq) -- node[bw, right=1pt]     {$\omega-(n-n_{q})$}   (kq);

\end{tikzpicture}
	\caption{Cotree of the complete multipartite graph
	$M=K_{1}^{c}\vee K_{2}^{c}\vee\cdots\vee K_{q}^{c}$ and the propagation of
	the bandwidth $\omega$ of $\PW_{\omega}(M)$. The bandwidth reaching each
	factor $K_{i}^{c}$, equal to $\omega-(n-n_i)$, is highlighted. Each $K_{i}^{c}$ is a union of $n_{i}$ isolated vertices, and unions leave the
   bandwidth unchanged, so every vertex of $V_{i}$ receives
   $\omega-(n-n_{i})=\omega-d(v)$, in agreement with
   Corollary~\ref{corollary_degree}.}
	\label{fig_multipartitecotree}
\end{figure*}

Let $M$ be as in Definition~\ref{def_multipartite}. Its cotree is a join of the
$q$ cotrees of the graphs $K_i^{c}$, each of which is a union of $n_i$ isolated
vertices; see Fig.~\ref{fig_multipartitecotree}. Because $K_i^{c}$ carries $n_i$
vertices and is joined to the remaining $n-n_i$, the bandwidth reaching it is
$\omega-(n-n_i)$, and the bandwidth reaching each of its vertices is the same,
since unions do not change the bandwidth. This is consistent with
Corollary~\ref{corollary_degree}: every vertex of $V_i$ has degree $n-n_i$
in $M$.

The set $R(\omega)$ of~\eqref{eq_activeparts} collects the parts whose vertices
carry a nonnegative propagated bandwidth: indeed $\omega-(n-n_i)\geq 0$ is
equivalent to $n_i \geq n-\omega$. Theorem~\ref{theorem_multipartteuniq} states
that a minimal uniqueness set must take at least all but one vertex from each part
indexed by $R(\omega)$, and may place its single remaining sample anywhere,
including in a part outside $R(\omega)$. That last freedom is the token of
Definition~\ref{def_admissible} in this concrete setting, and it is the reason
why a criterion based on the sign of $\bw(v)$ alone cannot be correct: the extra
sample may legitimately be taken at a vertex $v$ with $\bw(v)<0$.

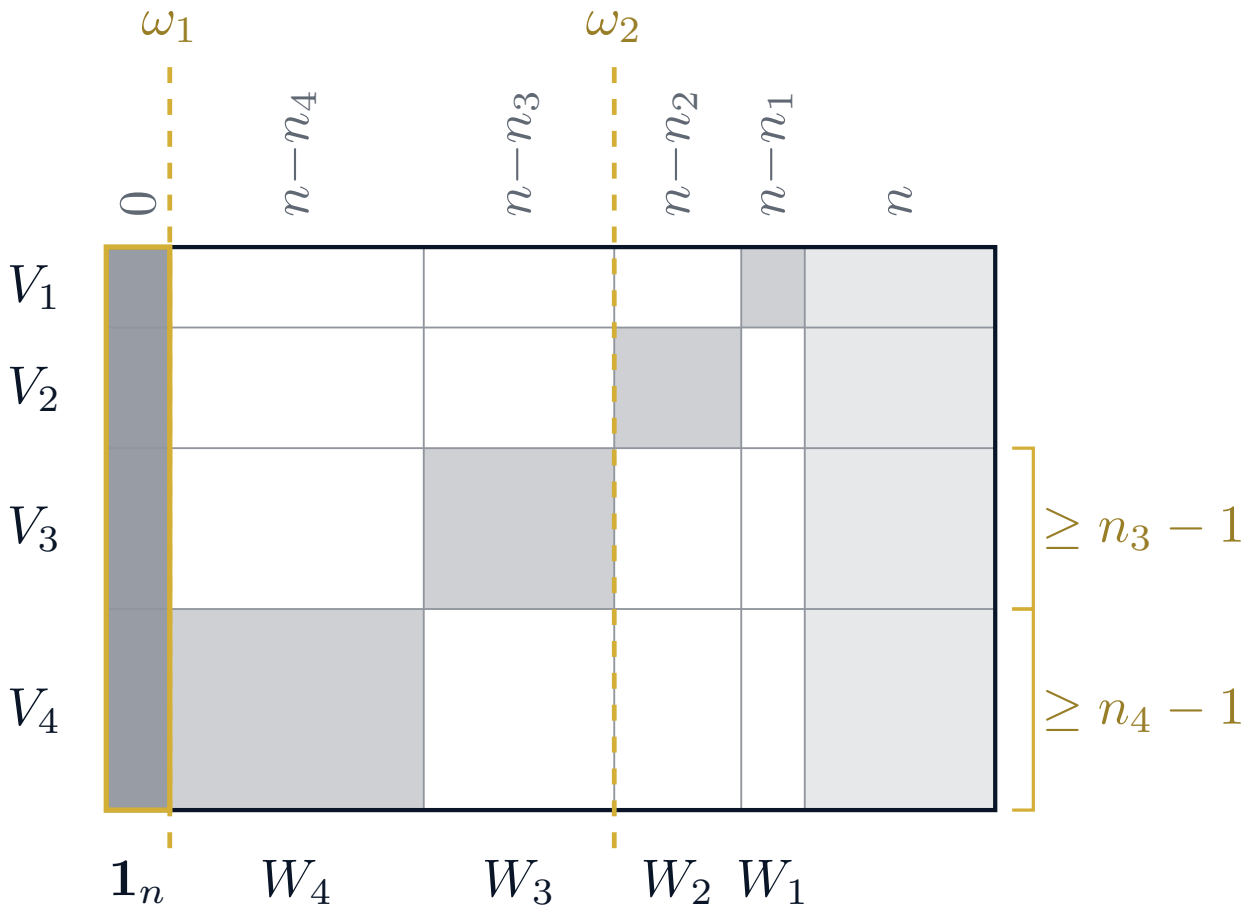
\begin{figure}[t]
	\centering
\begin{tikzpicture}[scale=1.4,
    sup/.style  = {fill=aspnavy!20},                  
    con/.style  = {fill=aspnavy!42},                  
    top/.style  = {fill=aspnavy!10},                  
    bl/.style   = {draw=aspnavy!45, line width=0.35pt},
    frame/.style= {draw=aspnavy, line width=0.8pt},
    cut/.style  = {aspgold, line width=0.9pt, dashed},
    rl/.style   = {font=\normalsize, text=aspnavy, inner sep=1.5pt},
    cl/.style   = {font=\normalsize, text=aspnavy, inner sep=1.5pt},
    el/.style   = {font=\normalsize, text=aspnavy!65, inner sep=1.5pt},
    gl/.style   = {font=\normalsize, text=aspgold!72!black, inner sep=1.5pt}]


\fill[con] (0.00,0.00) rectangle (0.30,2.66);          
\fill[sup] (0.30,0.00) rectangle (1.50,0.95);          
\fill[sup] (1.50,0.95) rectangle (2.40,1.71);          
\fill[sup] (2.40,1.71) rectangle (3.00,2.28);          
\fill[sup] (3.00,2.28) rectangle (3.30,2.66);          
\fill[top] (3.30,0.00) rectangle (4.20,2.66);          

\foreach \y in {0.95,1.71,2.28} \draw[bl] (0,\y)--(4.20,\y);
\foreach \x in {0.30,1.50,2.40,3.00,3.30} \draw[bl] (\x,0)--(\x,2.66);
\draw[frame] (0,0) rectangle (4.20,2.66);
\draw[aspgold, line width=1.0pt] (0.00,0.00) rectangle (0.30,2.66);

\draw[cut] (0.30,-0.18) -- (0.30,3.52);
\draw[cut] (2.40,-0.18) -- (2.40,3.52);
\node[gl] at (0.30,3.70) {$\omega_1$};
\node[gl] at (2.40,3.70) {$\omega_2$};

\node[rl] at (-0.34,2.47) {$V_1$};
\node[rl] at (-0.34,1.99) {$V_2$};
\node[rl] at (-0.34,1.33) {$V_3$};
\node[rl] at (-0.34,0.47) {$V_4$};
\node[gl] at (4.9,1.33) {$\geq n_3-1$};
\node[gl] at (4.9,0.47) {$\geq n_4-1$};
\draw[aspgold, line width=0.6pt] (4.28,0.95)--(4.38,0.95)--(4.38,1.71)--(4.28,1.71);
\draw[aspgold, line width=0.6pt] (4.28,0.00)--(4.38,0.00)--(4.38,0.95)--(4.28,0.95);

\node[el, rotate=90, anchor=west] at (0.15,2.76) {$0$};
\node[el, rotate=90, anchor=west] at (0.90,2.76) {$n{-}n_4$};
\node[el, rotate=90, anchor=west] at (1.95,2.76) {$n{-}n_3$};
\node[el, rotate=90, anchor=west] at (2.70,2.76) {$n{-}n_2$};
\node[el, rotate=90, anchor=west] at (3.15,2.76) {$n{-}n_1$};
\node[el, rotate=90, anchor=west] at (3.75,2.76) {$n$};

\node[cl] at (0.15,-0.34) {$\mathbf{1}_n$};
\node[cl] at (0.90,-0.34) {$W_4$};
\node[cl] at (1.95,-0.34) {$W_3$};
\node[cl] at (2.70,-0.34) {$W_2$};
\node[cl] at (3.15,-0.34) {$W_1$};

\end{tikzpicture}
	\caption{Support of the eigenvectors of the combinatorial Laplacian of a
	complete multipartite graph. The vectors spanning $\PW_{\omega}(M)$ for a
	given $\omega$ are those to the left of the corresponding vertical line;
	selecting rows so that the columns of the resulting submatrix remain linearly
	independent forces at least $n_i-1$ samples in each part indexed by $R(\omega)$. Here $q=4$ and $(n_1,n_2,n_3,n_4)=(2,3,4,5)$, so $n=14$.
   At $\omega_1$ the space is $\spn\{\mathbf{1}_n\}$ and $R(\omega_1)=\emptyset$;
   at $\omega_2$ we have $R(\omega_2)=\{3,4\}$ and
   $\dim\PW_{\omega_2}(M)=1+3+4=8$.}
	\label{fig_multipartitePW}
\end{figure}

Figure~\ref{fig_multipartitePW} makes the mechanism visible. The eigenvectors
associated with the eigenvalue $n-n_i$ are supported on $V_i$ and sum to zero
there; sampling fewer than $n_i-1$ vertices of $V_i$ leaves a nonzero vector of
that block invisible, while the single global constant $\mathbf{1}_n$ accounts
for the one additional sample.

\begin{remark}
Taking $q=n$ and $n_i=1$ for all $i$ recovers the complete graph $K_n$. All the terms
$n_i-1$ in~\eqref{eq_multipartite_char} are then zero, so for $0\leq\omega<n$ any
single vertex is a minimal uniqueness set; consistently, $\PW_{\omega}(K_n)$ is
spanned by $\mathbf{1}_n$. For $\omega\geq n$ the only uniqueness set is
$V(K_n)$. Taking $q=2$ recovers complete bipartite graphs.
\end{remark}

\section{Numerical Experiments: Cograph Modeling}\label{sec_numexp}

The results of the previous sections are exact for cographs. Many graphs of
interest are not cographs but are close to one, and it is natural to ask whether
a uniqueness set computed from a cograph model remains useful on a graph obtained
by perturbing it. This section reports an experiment addressing that question.


\subsection{Setup}\label{sec_numexp_setup}

\paragraph*{Model graphs}
A connected cograph $\mathcal{G}$ on $N=500$ vertices is generated by a growth
process. A small random cograph on $b\sim\mathcal{U}\{1,\dots,4\}$ fresh vertices
is built by merging its vertices pairwise at random, each merge being a join or a
union with equal probability; this block is then attached to the current cograph
by a join with probability $0.3$ and by a union otherwise. The process is repeated
until all $N$ vertices are used, the last attachment being a join so that
$\mathcal{G}$ is connected. The resulting graphs have on average $35{,}084$ edges
(between $27{,}721$ and $42{,}370$ over the realizations). The blocks
are small, so $\mathcal{G}$ has many small modules, and
$\dim\PW_\omega(\mathcal{G})$ takes values close to all the numbers of samples
considered below.

\paragraph*{Perturbed graphs}
The graph $G$ is obtained from $\mathcal{G}$ by deleting $t/2$ edges and adding
$t/2$ non-edges, all chosen uniformly at random, so that the number of edges is
preserved. We use $t\in\{0,250,1000,4000\}$, corresponding to $0\%$, $0.7\%$,
$2.9\%$ and $11.4\%$ of the edges of $\mathcal{G}$ on average. For $t>0$ the
graph $G$ is in general not a cograph.

\paragraph*{Bandwidths and sampling rates}
For each target $K\in\{10,20,40,60,80,100,130,160,200,250\}$ we select the
integer bandwidth $\omega$ for which $\dim\PW_\omega(\mathcal{G})$ is closest to
$K$, and from then on write $K$ for that exact dimension. The Laplacian spectrum of a
cograph is integral, as follows from Lemma~\ref{Tjoin} by induction on the
cotree, so integer bandwidths reach every dimension that occurs. The value
$\dim\PW_\omega(\mathcal{G})$ is computed from the cotree alone by Corollary~\ref{corollary_dimension}, without any spectral
information. All sampling sets below have exactly $K$ elements, that is, the
sampling is critical.

\paragraph*{Sampling rules}
Four rules are compared.
\begin{enumerate}
\item \emph{Algorithm~\ref{alg_coguniqsets} on $\mathcal{G}$} (ours): the minimal
      uniqueness set of $\PW_\omega(\mathcal{G})$ returned by
      Algorithm~\ref{alg_coguniqsets}, resolving each free choice in favor of
      the child with fewer leaves. It uses the cotree of $\mathcal{G}$ only, and
      in particular has no access to $G$.
\item \emph{Anis et al.\ on $G$}: the greedy spectral-proxy method
      of~\cite{anis2016efficient} applied to the true graph $G$. At each step it
      computes the minimizer $\boldsymbol{\phi}^{\ast}$ of
      $\Vert\mathbf{L}_G^{k}\boldsymbol{\phi}\Vert/\Vert\boldsymbol{\phi}\Vert$
      over signals vanishing on the current set $S$, and adds
      $\argmax_{i\notin S}\vert\boldsymbol{\phi}^{\ast}(i)\vert$ to $S$. We use
      proxy order $k=4$. This rule has full spectral access to the graph on
      which the signals live and serves as a reference.
\item \emph{Anis et al.\ on $\mathcal{G}$}: the same method applied to the model
      $\mathcal{G}$. Comparing it with the previous rule isolates the cost of
      using the model instead of the true graph, independently of the selection
      rule; comparing it with ours isolates the effect of the selection rule
      when both use the same model.
\item \emph{Uniform random}: $K$ vertices chosen uniformly at random, redrawn for
      every signal.
\end{enumerate}
Because the method of~\cite{anis2016efficient} produces nested sets, a single
greedy run provides its sets for every $K$.

\paragraph*{Signals and metrics}
Let $\mathbf{U}_K\in\R^{N\times K}$ collect the $K$ Laplacian eigenvectors of
$G$ with the smallest eigenvalues, so that the signal space is the
$K$-dimensional low-frequency space of the \emph{true} graph. For each graph,
each $K$ and each rule, we draw $20$ signals
$\boldsymbol{x}=\mathbf{U}_K\boldsymbol{c}$ with
$\boldsymbol{c}\sim\mathcal{N}(\mathbf{0},\mathbf{I}_K)$, observe
$\boldsymbol{y}=\boldsymbol{x}_S+\boldsymbol{\eta}$ with
$\boldsymbol{\eta}\sim\mathcal{N}(\mathbf{0},10^{-4}\mathbf{I}_K)$, and
reconstruct
\begin{equation}\label{eq_numexp_recon}
\widehat{\boldsymbol{x}}=\mathbf{U}_K\,(\mathbf{U}_K)_{S,[K]}^{\dagger}\,\boldsymbol{y},
\end{equation}
where the pseudo-inverse discards singular values below $10^{-10}$ times the
largest one. We record three quantities:
\begin{itemize}
\item the \emph{uniqueness rate}, the fraction of sets for which
      $\sigma_{\min}\bigl((\mathbf{U}_K)_{S,[K]}\bigr)>10^{-8}$, that is, for
      which $S$ is numerically a uniqueness set for the low-frequency space of
      $G$;
\item the \emph{conditioning} $\sigma_{\min}\bigl((\mathbf{U}_K)_{S,[K]}\bigr)$,
      which controls how strongly noise is amplified by~\eqref{eq_numexp_recon};
\item the \emph{relative error}
      $\Vert\widehat{\boldsymbol{x}}-\boldsymbol{x}\Vert/\Vert\boldsymbol{x}\Vert$,
      summarized by its median over the $20$ signals.
\end{itemize}
The uniqueness rate tests the property that the theory of
Sections~\ref{sec_uniqcographs} and~\ref{sec_threshold} is about, and does not
depend on the noise level; the other two quantities measure how well that
property survives quantitatively. The experiment is repeated over $R=10$
independent realizations of $\mathcal{G}$. Table~\ref{tab_numexp_params}
summarizes the parameters.

\begin{table}[t]
\centering
\caption{Parameters of the numerical experiment.}
\label{tab_numexp_params}
\footnotesize
\begin{tabular}{@{}ll@{}}
\hline
number of vertices $N$                     & $500$\\
model graph                                & growth cograph\\
\quad attachment by join                   & probability $0.3$\\
\quad block size                           & $1$ to $4$ vertices\\
modified edges $t$                         & $0$, $250$, $1000$, $4000$\\
number of samples $K$                      & $10$ to $250$ (ten values)\\
realizations $R$                           & $10$\\
signals per configuration                  & $20$\\
noise standard deviation                   & $10^{-2}$\\
proxy order $k$~\cite{anis2016efficient}   & $4$\\
threshold on $\sigma_{\min}$               & $10^{-8}$\\
\hline
\end{tabular}
\end{table}

\subsection{Results}\label{sec_numexp_results}

\begin{figure*}[t]
	\centering
    \input{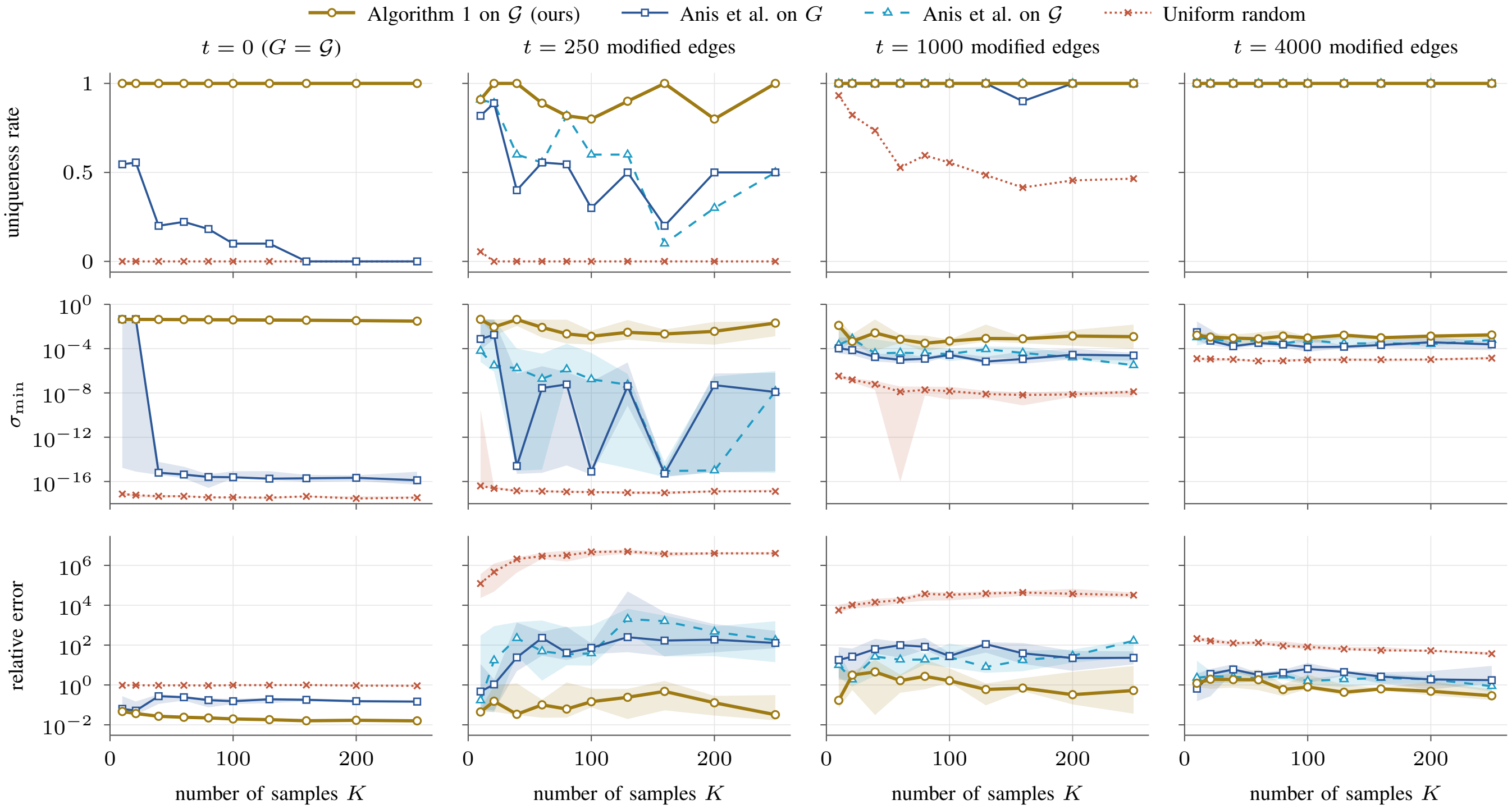}
	\caption{Sampling sets computed on a cograph model $\mathcal{G}$ and used on a
	perturbed graph $G$ with $t$ modified edges ($N=500$). Top row: uniqueness
	rate, averaged over $10$ realizations. Middle row: smallest singular value of
	the sampled eigenvector matrix. Bottom row: median relative reconstruction
	error. In the middle and bottom rows, lines are medians over realizations and
	bands are interquartile ranges. At $t=0$ the two
	curves of~\cite{anis2016efficient} coincide and only one is shown.}
	\label{fig_simresults}
\end{figure*}

The results are shown in Fig.~\ref{fig_simresults}. Pooled over all values of
$K$, the uniqueness rates are the following.

\begin{center}
\footnotesize
\begin{tabular}{@{}lcccc@{}}
\hline
                                   & $t=0$  & $t=250$ & $t=1000$ & $t=4000$\\
\hline
Algorithm~\ref{alg_coguniqsets} on $\mathcal{G}$ & $100\%$ & $91\%$ & $100\%$ & $100\%$\\
Anis et al.\ on $G$                & $19\%$ & $52\%$ & $99\%$  & $100\%$\\
Anis et al.\ on $\mathcal{G}$      & $19\%$ & $59\%$ & $100\%$ & $100\%$\\
Uniform random                     & $0\%$  & $1\%$  & $60\%$  & $100\%$\\
\hline
\end{tabular}
\end{center}

\paragraph*{The unperturbed cograph}
At $t=0$ the sets of Algorithm~\ref{alg_coguniqsets} are uniqueness sets in every
case, as Theorem~\ref{theorem_cotree_characterization} guarantees, with
$\sigma_{\min}\approx 4\times10^{-2}$ and a median relative error of about
$2\times10^{-2}$, that is, at the noise level. By contrast, the method
of~\cite{anis2016efficient} returns a uniqueness set in only $19\%$ of the cases,
and uniform random sets essentially never do.

The failures of~\cite{anis2016efficient} on the cograph have a precise
structural explanation. All the sets have $K=\dim\PW_\omega(\mathcal{G})$ elements,
so by Proposition~\ref{prop_nodebalance} a set fails exactly when it violates the
node-balance condition~\eqref{eq_nodebalance} at some node of the cotree, that is,
when it places too many or too few samples in the leaf set of that node. The leaf
set of a cotree node is a module of $\mathcal{G}$: every vertex outside it is
adjacent either to all of its vertices or to none. Every cograph with at least two
vertices contains such modules, the smallest of them being pairs of twins. The
greedy rule of~\cite{anis2016efficient}, which was designed for generic graphs,
does not take them into account, whereas Algorithm~\ref{alg_coguniqsets} satisfies
the node-balance condition by construction.

\paragraph*{Small perturbations}
At $t=250$, that is, with $0.7\%$ of the edges modified, the cograph-based sets
remain uniqueness sets for the low-frequency space of $G$ in $91\%$ of the cases,
whereas the method of~\cite{anis2016efficient} applied to $G$ itself succeeds in
$52\%$ of them. Among the failures, $8$ of the $9$ cograph-based sets and $46$ of
the $48$ sets of~\cite{anis2016efficient} are singular to working precision
($\sigma_{\min}<10^{-12}$). The cograph-based sets are also better conditioned,
with a median $\sigma_{\min}$ of $5.5\times10^{-3}$ against $2.5\times10^{-8}$ when
pooled over all $K$, and their pooled median relative error is $7\times10^{-2}$,
against $47$ for~\cite{anis2016efficient} on $G$.

It is not the modules that survive the perturbation: at $t=250$ only about $6\%$ of the
leaf sets of the internal cotree nodes other than the root are still modules
of $G$. What survives is
the signal space. The average squared cosine of the principal angles between the
$K$-dimensional low-frequency spaces of $\mathcal{G}$ and of $G$, pooled over all
$K$, is $0.98$ at $t=250$, and still $0.95$ at $t=1000$ and $0.89$ at $t=4000$. A
set that samples the first space in a well-conditioned way can then be expected to
remain a uniqueness set for the second, with a conditioning that deteriorates as
the two spaces separate.

\paragraph*{Larger perturbations}
At $t=1000$ and $t=4000$ all three structured rules return uniqueness sets in
essentially every case; uniform random sets do so in $60\%$ of the cases at $t=1000$
and in all of them at $t=4000$, so at that level the uniqueness rate no longer
distinguishes the rules and only the conditioning does. Pooled
over all $K$, the cograph-based sets remain better conditioned than those
of~\cite{anis2016efficient} computed on the true graph, with median
$\sigma_{\min}$ of $6.8\times10^{-4}$ and $1.2\times10^{-3}$ against
$2.3\times10^{-5}$ and $2.4\times10^{-4}$, and their reconstruction error is
correspondingly lower.

We stress, however, that at these perturbation levels the reconstruction error of
the cograph-based sets is itself large: its pooled median is $1.0$ at $t=1000$ and
$0.67$ at $t=4000$. For comparison, it is $40$ and $3.2$
for~\cite{anis2016efficient} on $G$, and $2.5\times10^{4}$ and $88$ for uniform
random sets. The sets returned by Algorithm~\ref{alg_coguniqsets} are still
uniqueness sets, but with $\sigma_{\min}$ of the order of $10^{-3}$ the noise of
standard deviation $10^{-2}$ is amplified to the level of the signal. This is the
price of selecting the vertices from $\mathcal{G}$ without any knowledge of $G$,
and it is not inherent to critical sampling: when $\mathbf{U}_K$ is available,
sets of $K$ vertices with a much larger $\sigma_{\min}$ can be found, for instance
by a QR factorization of $\mathbf{U}_K^{T}$ with column pivoting. Drawing more than
$K$ samples would also reduce the amplification; we do not pursue this here.

\paragraph*{Cost}
Algorithm~\ref{alg_coguniqsets} requires $O(N)$ additions and comparisons on the
cotree (Theorem~\ref{theorem:mainreslt00}); in our implementation it takes about
$0.6$\,ms for $N=500$ and $K\approx250$. The method of~\cite{anis2016efficient}
requires, at each of its $K$ steps, an extremal eigenvector or singular vector of
a matrix of size of order $N$. Our implementation of it, which computes these
vectors directly rather than with the iterative schemes recommended
in~\cite{anis2016efficient}, takes about $25$\,s for the same instance; this
figure should therefore be read as an upper bound on its cost rather than as a
benchmark.

\subsection{Discussion}\label{sec_numexp_discussion}

Two conclusions can be drawn. First, a uniqueness set computed from the cotree of
a cograph remains a uniqueness set for the low-frequency space of a perturbed
graph in the large majority of cases and, pooled over sampling rates, is better
conditioned than the set computed by the spectral-proxy method
of~\cite{anis2016efficient}, with proxy order $k=4$, on the perturbed graph itself.
The advantage is largest when the perturbation is small, which is when the
low-frequency spaces of $\mathcal{G}$ and $G$ are closest; for larger perturbations
the property of being a uniqueness set is preserved, but the reconstruction from
noisy critical samples is not accurate. Second, these sets are obtained without any
spectral computation.

The experiment has limitations. The comparison involves a single spectral
selection rule with a fixed proxy order, and does not extend to spectral rules in
general. The model $\mathcal{G}$ is generated at random
and perturbed, rather than fitted to a given graph, so it does not address how
to construct a good cograph approximation of a graph that is not close to a
cograph by design; for that question we refer to the cograph editing problem
studied in~\cite{Khnl2014orthoDeprimeAT,hellmuth1}. 

\section{Conclusions}\label{sec_conclusions}

We characterized the minimal uniqueness sets of the Paley--Wiener spaces of a
cograph in terms of its cotree. The characterization
(Theorem~\ref{theorem_cotree_characterization}) is complete: minimal uniqueness
sets correspond exactly to the admissible labelings of the cotree, which
distribute a conserved token from the root to the leaves. The underlying
mechanism is a single decomposition lemma
(Lemma~\ref{lemma_decomposition}) that treats unions and joins uniformly: at
each cotree node the Paley--Wiener space either splits as an internal direct sum
along the two branches, or splits subject to one scalar gluing constraint, and
which of the two occurs is decided by comparing the propagated bandwidth with a
critical value read off the cotree. The resulting algorithm needs only additions
and comparisons on the nodes of the cotree, and therefore avoids the spectral
computations and the geodesic distances on which many methods for general graphs
rely. The characterization also has an equivalent form that only counts samples
(Proposition~\ref{prop_nodebalance}): a set of the right size is a minimal
uniqueness set if and only if the number of its elements below each cotree node
takes one of two consecutive values, which certifies a candidate sampling set in
linear time.

Two by-products are worth isolating. The dimension of the Paley--Wiener space
admits a closed-form expression as a count of cotree nodes
(Corollary~\ref{corollary_dimension}), and the bandwidth propagated to a vertex
equals $\omega-d(v)$ for every cograph (Corollary~\ref{corollary_degree}). The
second identity is appealing but must be handled with care: on a cograph with
three vertices, a set of the right size whose vertices all satisfy
$\omega-d(v)\geq0$ may fail to be a uniqueness set, and it can happen that every
minimal uniqueness set contains a vertex that violates the condition
(Example~\ref{example_counterexample}). The reason is structural. When the
propagated bandwidth fails to reach the critical value of a node, the two
branches are glued by one scalar constraint and the sample that resolves it may
be drawn from either branch; no test applied to vertices one at a time can
express that alternative. The token bookkeeping is what keeps track of it.

For the two distinguished subfamilies the recursion unwinds in closed form. For
complete multipartite graphs we described \emph{all} minimal uniqueness sets:
at least all but one vertex must be taken from each sufficiently large part, and one
further vertex may be placed anywhere
(Theorem~\ref{theorem_multipartteuniq}). For threshold graphs the rule is as
simple as possible: the $\dim\PW_{\omega}(G)$ vertices of lowest degree always
form a minimal uniqueness set, for every tie-breaking
(Theorem~\ref{theorem:thrgrpsuniq}). This last statement is special to threshold
graphs, whose cotrees are caterpillars, and does not survive the passage to
general cographs.

The numerical results indicate that uniqueness sets computed on a cograph remain,
in most cases, uniqueness sets for the low-frequency space of graphs obtained from
it by modifying some of its edges. Their conditioning deteriorates, however, and
with noisy critical samples the reconstruction is accurate only when the
perturbation is small. This suggests that cographs can serve as simple models of
graphs that are close to them. Several questions remain open. Among all the
minimal uniqueness sets described by the cotree, it would be useful to select one
that is well conditioned. It would also be of interest to bound the degradation of
a uniqueness set under edge perturbations, and to develop algorithms that fit a
cograph to a given graph with the explicit objective of preserving uniqueness
sets.

\bibliographystyle{IEEEtran}
\bibliography{biblio}


\clearpage
\newpage
\begin{center}
{\LARGE \textbf{Supplementary Material}}\\[1em]
\end{center}

\appendices

\section{A block determinant lemma}\label{appendix_matrixlemmas}

\begin{lemma}\label{Lblock}
Let
\[
\mathbf{M} = \begin{pmatrix}
\mathbf{A} & \mathbf{0}_{n_1 \times n_2} \\
\mathbf{C} & \mathbf{D}
\end{pmatrix}
\]
with $\mathbf{A} \in \R^{n_1 \times n_1}$, $\mathbf{C} \in \R^{n_2 \times n_1}$
and $\mathbf{D} \in \R^{n_2 \times n_2}$. Then $\mathbf{M}$ is invertible if and
only if $\mathbf{A}$ and $\mathbf{D}$ are invertible.
\end{lemma}
\begin{proof}
If $\mathbf{D}$ is singular its columns are dependent, and since the block above
$\mathbf{D}$ vanishes the last $n_2$ columns of $\mathbf{M}$ are dependent, so
$\mathbf{M}$ is singular. If $\mathbf{A}$ is singular its rows are dependent,
and the first $n_1$ rows of $\mathbf{M}$ are $(\mathbf{A}\ \ \mathbf{0})$, hence
dependent. Conversely, if $\mathbf{D}$ is invertible the Schur complement
formula gives
$\det \mathbf{M} = \det \mathbf{D}\cdot\det(\mathbf{A}-\mathbf{0}_{n_1\times n_2}\mathbf{D}^{-1}\mathbf{C})
= \det\mathbf{A}\,\det\mathbf{D}$, which is nonzero when $\mathbf{A}$ is also
invertible.
\end{proof}

\section{Proof of Proposition~\ref{Pminor}}\label{appendix_propositionPminor}
\begin{proof}
$(2)\Rightarrow(1)$. Suppose $\vert S\vert=k$ and $\mathbf{W}_{S,[k]}$ is
nonsingular. Let $\boldsymbol{f}=\sum_{i=1}^{k}a_i\boldsymbol{w}_i \in U$
satisfy $\boldsymbol{f}_S=\mathbf{0}_{\vert S\vert}$, that is
$\mathbf{W}_{S,[k]}\,\boldsymbol{a}=\mathbf{0}$. Nonsingularity gives
$\boldsymbol{a}=\mathbf{0}$ and hence $\boldsymbol{f}=\mathbf{0}_n$, so $S$ is a
uniqueness set. It is minimal because, by the implication proved next, every
uniqueness set has at least $k$ elements, and $\vert S\vert=k$.

$(1)\Rightarrow(2)$. Assume $S$ is a minimal uniqueness set. If
$\vert S\vert<k$ then the vectors
$(\boldsymbol{w}_1)_S,\dots,(\boldsymbol{w}_k)_S$ of $\R^{\vert S\vert}$ are
linearly dependent, so there are scalars $a_1,\dots,a_k$, not all zero, with
\begin{equation}\label{ElinS}
\sum_{i=1}^{k}a_i(\boldsymbol{w}_i)_S=\mathbf{0}_{\vert S\vert}.
\end{equation}
Then $\boldsymbol{f}:=\sum_i a_i\boldsymbol{w}_i$ vanishes on $S$, hence
$\boldsymbol{f}=\mathbf{0}_n$, contradicting the linear independence of
$\boldsymbol{w}_1,\dots,\boldsymbol{w}_k$. Therefore $\vert S\vert\geq k$.

Suppose next $\vert S\vert>k$. If~\eqref{ElinS} holds for some scalars, then as
above $\sum_i a_i\boldsymbol{w}_i=\mathbf{0}_n$ and hence all $a_i$ vanish;
thus $(\boldsymbol{w}_1)_S,\dots,(\boldsymbol{w}_k)_S$ are independent, so
$\mathbf{W}_{S,[k]}$ has rank $k$. Since row rank equals column rank there is
$S'\subseteq S$ with $\vert S'\vert=k$ such that $\mathbf{W}_{S',[k]}$ is
nonsingular. By the implication already proved, $S'$ is a uniqueness set, and
$S'\subsetneq S$ contradicts minimality. Hence $\vert S\vert=k$.

Finally, if $\vert S\vert=k$ and $\mathbf{W}_{S,[k]}$ were singular,
\eqref{ElinS} would hold with some $a_i\neq0$, giving a nonzero
$\boldsymbol{f}\in U$ vanishing on $S$ and contradicting that $S$ is a
uniqueness set.
\end{proof}

\section{Proofs of Lemmas~\ref{lemma_splitsum} and~\ref{lemma_gluedsum}}
\label{appendix_splitglued}

Throughout, $A_i=\spn\{\mathbf{1}_{n_i}\}\oplus B_i\subseteq\R^{V_i}$ as
in~\eqref{eq_AiBi}, and we set $\beta_i:=\dim B_i$, so $\dim A_i=\beta_i+1$.

\begin{proof}[Proof of Lemma~\ref{lemma_splitsum}]
Choose bases of $U_1$ and $U_2$; their zero-padded union is a basis of $U$, so
$\dim U=\dim U_1+\dim U_2$. Let $\mathbf{W}$ be the corresponding matrix with
the rows of $V_1$ listed first, so that
$\mathbf{W}=\left(\begin{smallmatrix}\mathbf{W}^{(1)}&\mathbf{0}\\
\mathbf{0}&\mathbf{W}^{(2)}\end{smallmatrix}\right)$, the columns of
$\mathbf{W}^{(i)}$ being the chosen basis of $U_i$.

Suppose $S$ is a minimal uniqueness set for $U$, so $\vert S\vert=\dim U$ by
Proposition~\ref{Pminor}. If $\vert S_1\vert<\dim U_1$ then the columns of
$\mathbf{W}^{(1)}_{S_1,\cdot}$ are dependent, and the corresponding nonzero
combination, extended by zero on $V_2$, lies in $U$ and vanishes on $S$, a
contradiction. Hence $\vert S_i\vert\geq\dim U_i$ for both $i$, and equality
follows by counting. The sampled matrix $\mathbf{W}_{S,\cdot}$ is then square and
block diagonal with square blocks $\mathbf{W}^{(i)}_{S_i,\cdot}$, so by
Lemma~\ref{Lblock} it is nonsingular if and only if both blocks are;
Proposition~\ref{Pminor} applied to $U_1$ and $U_2$ gives the conclusion.
Conversely, if $S_i$ is a minimal uniqueness set for $U_i$ for both $i$, the two
blocks are square and nonsingular, hence so is $\mathbf{W}_{S,\cdot}$, and
$\vert S\vert=\dim U$; Proposition~\ref{Pminor} shows $S$ is a minimal
uniqueness set for $U$.
\end{proof}

\begin{proof}[Proof of Lemma~\ref{lemma_gluedsum}]
The map $A_1\oplus A_2\to\R$, $\boldsymbol{g}_1\oplus\boldsymbol{g}_2\mapsto
\alpha_1\overline{\boldsymbol{g}}_1-\alpha_2\overline{\boldsymbol{g}}_2$, is a
linear functional whose kernel is $U$. It is not zero, because
$\mathbf{1}_{n_1}\oplus\mathbf{0}\in A_1\oplus A_2$ has image $\alpha_1\neq0$;
hence $\dim U=\dim A_1+\dim A_2-1=\beta_1+\beta_2+1$.

($\Leftarrow$) Assume, say, that $S_1$ is a minimal uniqueness set for $A_1$ and
$S_2$ one for $B_2$; then $\vert S\vert=(\beta_1+1)+\beta_2=\dim U$. Let
$\boldsymbol{g}_1\oplus\boldsymbol{g}_2\in U$ vanish on $S$. Since
$\boldsymbol{g}_1\in A_1$ vanishes on $S_1$ we get $\boldsymbol{g}_1=\mathbf{0}$,
hence $\overline{\boldsymbol{g}}_1=0$ and, by the gluing constraint and
$\alpha_2\neq0$, $\overline{\boldsymbol{g}}_2=0$, i.e. $\boldsymbol{g}_2\in B_2$.
As $\boldsymbol{g}_2$ vanishes on $S_2$ we get $\boldsymbol{g}_2=\mathbf{0}$.
Thus $S$ is a uniqueness set, and it is minimal because
$\vert S\vert=\dim U$ and Proposition~\ref{Pminor} applies.

($\Rightarrow$) Let $S$ be a minimal uniqueness set for $U$, so
$\vert S\vert=\beta_1+\beta_2+1$ by Proposition~\ref{Pminor}. We first claim
$\vert S_i\vert\geq\beta_i$. If $\vert S_1\vert<\beta_1$, the restrictions to
$S_1$ of a basis of $B_1$ are dependent, so there is a nonzero
$\boldsymbol{a}_1\in B_1$ vanishing on $S_1$; then
$\boldsymbol{a}_1\oplus\mathbf{0}$ lies in $U$, because
$\overline{\boldsymbol{a}}_1=0$, and vanishes on $S$, a contradiction. Hence
$\vert S_1\vert\geq\beta_1$ and likewise $\vert S_2\vert\geq\beta_2$. Counting,
either $\vert S_1\vert=\beta_1+1$ and $\vert S_2\vert=\beta_2$, or
$\vert S_1\vert=\beta_1$ and $\vert S_2\vert=\beta_2+1$. Consider the first case,
the second being symmetric. Choose a basis of $U$ consisting of
$\mathbf{u}:=\alpha_2\mathbf{1}_{n_1}\oplus\alpha_1\mathbf{1}_{n_2}$ together
with bases of $B_1\oplus\mathbf{0}$ and $\mathbf{0}\oplus B_2$; this is a basis
since $\mathbf{u}\in U$ and $\dim U=\beta_1+\beta_2+1$. Ordering the columns as
$(B_1,\mathbf{u},B_2)$ and the rows with $V_1$ first, the sampled matrix has the
block form
\[
\mathbf{W}_{S,\cdot}=\begin{pmatrix}
\mathbf{X}_1 & \mathbf{0}_{(\beta_1+1)\times\beta_2}\\
\mathbf{Y} & \mathbf{X}_2
\end{pmatrix},
\]
where $\mathbf{X}_1$ has columns given by the restrictions to $S_1$ of the basis
of $B_1$ together with $\alpha_2\mathbf{1}$, and $\mathbf{X}_2$ has columns given
by the restrictions to $S_2$ of the basis of $B_2$. By Lemma~\ref{Lblock},
$\mathbf{W}_{S,\cdot}$ is nonsingular if and only if $\mathbf{X}_1$ and
$\mathbf{X}_2$ are. Since $\alpha_2\neq0$, the columns of $\mathbf{X}_1$ span the
restriction to $S_1$ of $\spn\{\mathbf{1}_{n_1}\}\oplus B_1=A_1$, so
$\mathbf{X}_1$ is nonsingular exactly when $S_1$ is a minimal uniqueness set for
$A_1$, and $\mathbf{X}_2$ is nonsingular exactly when $S_2$ is a minimal
uniqueness set for $B_2$, both by Proposition~\ref{Pminor}.
\end{proof}

\section{Proofs of Lemma~\ref{lemma_decomposition} and Proposition~\ref{prop_onestep}}
\label{appendix_decomposition}

We use the following classical description of the spectrum of a union and of a
join.

\begin{lemma}[item 2 is {\cite[Theorem 2.1]{merris1998laplacian}}]\label{Tjoin}
Let $G_1,G_2$ be graphs on disjoint vertex sets $V_1,V_2$ with
$n_i=\vert V_i\vert$ and $n=n_1+n_2$. Let the Laplacian eigenvalues of $G_i$ be
$0=\mu^{(i)}_1\leq\dots\leq\mu^{(i)}_{n_i}$ with orthogonal eigenvectors
$\mathbf{1}_{n_i}=\boldsymbol{u}^{(i)}_1,\dots,\boldsymbol{u}^{(i)}_{n_i}$. Then:
\begin{enumerate}
\item the Laplacian eigenvalues of $G_1\cup G_2$ are $0$, $0$, together with
      $\mu^{(1)}_j$ for $j\geq2$ and $\mu^{(2)}_j$ for $j\geq2$, with
      eigenvectors $\mathbf{1}_{n}$,
      $-n_2\mathbf{1}_{V_1}\oplus n_1\mathbf{1}_{V_2}$,
      $\boldsymbol{u}^{(1)}_j\oplus\mathbf{0}$ and
      $\mathbf{0}\oplus\boldsymbol{u}^{(2)}_j$;
\item the Laplacian eigenvalues of $G_1\vee G_2$ are $0$, $n$, together with
      $\mu^{(1)}_j+n_2$ for $j\geq2$ and $\mu^{(2)}_j+n_1$ for $j\geq2$, with
      the same eigenvectors as in item~1, the vector
      $-n_2\mathbf{1}_{V_1}\oplus n_1\mathbf{1}_{V_2}$ being now associated with
            the eigenvalue $n$.
\end{enumerate}
\end{lemma}
Item~1 holds because $\mathbf{L}_{G_1\cup G_2}$ is block diagonal with blocks
$\mathbf{L}_{G_1}$ and $\mathbf{L}_{G_2}$, and both
$\mathbf{1}_n$ and $-n_2\mathbf{1}_{V_1}\oplus n_1\mathbf{1}_{V_2}$ are constant on
each block.

\begin{proof}[Proof of Lemma~\ref{lemma_decomposition}]
Write $\boldsymbol{z}:=-n_2\mathbf{1}_{V_1}\oplus n_1\mathbf{1}_{V_2}$ and note
\begin{equation}\label{eq_spanz}
\spn\{\mathbf{1}_{n},\boldsymbol{z}\}
=\spn\{\mathbf{1}_{V_1}\oplus\mathbf{0},\ \mathbf{0}\oplus\mathbf{1}_{V_2}\}.
\end{equation}
By Lemma~\ref{Tjoin}, in both cases the eigenvectors of $G$ other than
$\mathbf{1}_n$ and $\boldsymbol{z}$ are the zero-padded eigenvectors
$\boldsymbol{u}^{(i)}_j$, $j\geq2$, and the one associated with
$\boldsymbol{u}^{(i)}_j$ has eigenvalue $\mu^{(i)}_j$ for a union and
$\mu^{(i)}_j+n_{3-i}$ for a join. In either case that eigenvalue is at most
$\omega$ precisely when $\mu^{(i)}_j\leq\omega_i$, with $\omega_i$ as
in~\eqref{eq_localbw}. Hence the zero-padded eigenvectors retained at bandwidth
$\omega$ span exactly $B_1\oplus\mathbf{0}$ and $\mathbf{0}\oplus B_2$ with
$B_i=\PWz_{\omega_i}(G_i)$. Finally $\boldsymbol{z}$ has eigenvalue $0$ for a
union and $n$ for a join, that is $\crit$ in both cases, so $\boldsymbol{z}$ is
retained if and only if $\omega\geq\crit$, i.e. if and only if $\gain=1$.

Suppose $\gain=0$. Then
$\PWh_\omega(G)=\spn\{\mathbf{1}_n\}\oplus(B_1\oplus\mathbf{0})\oplus(\mathbf{0}\oplus B_2)$,
whose elements are $\boldsymbol{g}_1\oplus\boldsymbol{g}_2$ with
$\boldsymbol{g}_i=c\mathbf{1}_{n_i}+\boldsymbol{a}_i$,
$\boldsymbol{a}_i\in B_i$ and a common $c\in\R$. Since $\boldsymbol{a}_i$ is
orthogonal to $\mathbf{1}_{n_i}$ we have $\overline{\boldsymbol{g}}_i=c$, so the
elements are exactly those described in~\eqref{eq_dec_a}. Removing the summand
$\spn\{\mathbf{1}_n\}$ gives~\eqref{eq_dec_b}.

Suppose $\gain=1$. Then
$\PWh_\omega(G)=\spn\{\mathbf{1}_n,\boldsymbol{z}\}\oplus(B_1\oplus\mathbf{0})\oplus(\mathbf{0}\oplus B_2)$,
and by~\eqref{eq_spanz} its elements are $\boldsymbol{g}_1\oplus\boldsymbol{g}_2$
with $\boldsymbol{g}_i=c_i\mathbf{1}_{n_i}+\boldsymbol{a}_i$ and $c_1,c_2$
independent, that is $\boldsymbol{g}_i\in A_i$ with no constraint, which
is~\eqref{eq_dec_c}. Since
$\langle\boldsymbol{g}_1\oplus\boldsymbol{g}_2,\mathbf{1}_n\rangle
= n_1\overline{\boldsymbol{g}}_1+n_2\overline{\boldsymbol{g}}_2$ and
$\PWz_\omega(G)=\PWh_\omega(G)\cap\mathbf{1}_n^{\perp}$, we
obtain~\eqref{eq_dec_d}.
\end{proof}

\begin{proof}[Proof of Proposition~\ref{prop_onestep}]
Apply Lemma~\ref{lemma_splitsum} with $U_i=A_i$ to~\eqref{eq_dec_c} and with
$U_i=B_i$ to~\eqref{eq_dec_b}, and Lemma~\ref{lemma_gluedsum}
to~\eqref{eq_dec_a} with $\alpha_1=\alpha_2=1$ and to~\eqref{eq_dec_d} with
$\alpha_1=n_1$ and $\alpha_2=-n_2$. In the four cases the number $m$ of indices
$i$ for which $S_i$ must be a minimal uniqueness set of $A_i=\PWh_{\omega_i}(G_i)$,
rather than of $B_i=\PWz_{\omega_i}(G_i)$, equals $2,0,1,1$ respectively, that is
$m=1+\gain$ for $\PWh_\omega(G)$ and $m=\gain$ for $\PWz_\omega(G)$. When $m=1$
Lemma~\ref{lemma_gluedsum} allows either choice of the index.
\end{proof}

\section{Proof of Theorem~\ref{theorem_cotree_characterization}}
\label{appendix_cotree_characterization}
\begin{proof}
We prove, by induction on the number of leaves of the subtree rooted at a node
$c$, the following statement: for every node $c$ and every $\sigma\in\{\tP,\tZ\}$,
the minimal uniqueness sets of $\PWh_{\bw(c)}(G_c)$ when $\sigma=\tP$, and of
$\PWz_{\bw(c)}(G_c)$ when $\sigma=\tZ$, are exactly the sets
$\{v\ \text{leaf below}\ c : \tau(v)=\tP\}$ where $\tau$ ranges over the maps
defined on the subtree rooted at $c$, satisfying $\tau(c)=\sigma$ and the balance
equation~\eqref{eq_tokenbalance} at every internal node of that subtree.

\emph{Base case.} If $c$ is a leaf $v$, then $G_c$ is the one-vertex graph, so
$\PWz_{\bw(v)}(\{v\})=\{0\}$ and $\PWh_{\bw(v)}(\{v\})=\spn\{1\}=\R$, for
\emph{every} value of $\bw(v)$, by~\eqref{eq_defPWz} and~\eqref{eq_defPWh}. The
unique minimal uniqueness set is therefore $\emptyset$ when $\sigma=\tZ$ and
$\{v\}$ when $\sigma=\tP$, which is what the statement asserts. The use of the
extended space is essential here: had we used $\PW_{\bw(v)}(\{v\})$, which is
$\{0\}$ for $\bw(v)<0$, the base case would be false. For the same reason
Lemma~\ref{lemma_decomposition}, on which the induction step rests, is stated for
$\PWh$, since the bandwidths $\omega_i$ may be negative.

\emph{Induction step.} Let $c$ be internal with children $c_1,c_2$. By
Definition~\ref{def_bookkeeping} the bandwidths $\bw(c_1),\bw(c_2)$ are exactly
the quantities $\omega_1,\omega_2$ of~\eqref{eq_localbw} associated with
$\omega=\bw(c)$, and $\crit(c)$, $\gain(c)$ coincide with $\crit$, $\gain$ there.
By Proposition~\ref{prop_onestep}, $S$ is a minimal uniqueness set for
$\PWh_{\bw(c)}(G_c)$ (resp.\ $\PWz_{\bw(c)}(G_c)$) if and only if
$S=S_1\cup S_2$ with $S_i\subseteq V(G_{c_i})$, where $S_i$ is a minimal
uniqueness set for $\PWh_{\bw(c_i)}(G_{c_i})$ for exactly $m$ of the two indices
and for $\PWz_{\bw(c_i)}(G_{c_i})$ for the others, with $m=1+\gain(c)$
(resp.\ $m=\gain(c)$). Assigning $\tau(c_i)=\tP$ to the indices of the first kind
and $\tau(c_i)=\tZ$ to the others, this is precisely
equation~\eqref{eq_tokenbalance} at $c$. Applying the induction hypothesis to
$c_1$ and to $c_2$ with the labels just assigned completes the step.

Taking $c$ to be the root, where $\bw=\omega$ and $\sigma=\tP$ by
Definition~\ref{def_admissible}, gives the theorem for $\PWh_\omega(G)$. When
$\omega\geq0$ we have $\PWh_\omega(G)=\PW_\omega(G)$, which gives the last
assertion.
\end{proof}

\section{Proofs of Corollaries~\ref{corollary_dimension} and~\ref{corollary_degree},
and of Proposition~\ref{prop_nodebalance}}\label{appendix_corollaries}

\begin{proof}[Proof of Corollary~\ref{corollary_dimension}]
Fix an admissible labeling $\tau$, which exists because the right-hand side
of~\eqref{eq_tokenbalance} lies in $\{0,1,2\}$. Summing~\eqref{eq_tokenbalance}
over all internal nodes $c$ of $T$, each non-root node appears exactly once on
the left-hand side as a child and, if internal, exactly once on the right-hand
side. Writing $N_{\tP}$ for the number of nodes labeled $\tP$ and separating
the root, the two sides give
\[
N_{\tP}-\mathbf{1}[\tau(\mathrm{root})=\tP]
= (N_{\tP}-L_{\tP}) + \sum_{c\ \text{internal}}\gain(c),
\]
where $L_{\tP}=\vert S(\tau)\vert$ is the number of leaves labeled $\tP$. Since
$\tau(\mathrm{root})=\tP$ this reads
$\vert S(\tau)\vert = 1+\sum_{c}\gain(c)$. By
Theorem~\ref{theorem_cotree_characterization} and Proposition~\ref{Pminor},
$\vert S(\tau)\vert = \dim\PWh_\omega(G)$, which is~\eqref{eq_dimformula}. The
last assertion follows from $\PWh_\omega(G)=\PW_\omega(G)$ for $\omega\geq0$.
\end{proof}

\begin{proof}[Proof of Corollary~\ref{corollary_degree}]
Let $v$ be a leaf and let $c^{(0)}=\mathrm{root},c^{(1)},\dots,c^{(r)}=v$ be the
path from the root to $v$. By~\eqref{eq_bwprop},
\[
\bw(v)=\omega-\sum_{\substack{t\,:\,c^{(t)}\ \text{is a join node}}} n_{s(t)},
\]
where $s(t)$ denotes the sibling of $c^{(t+1)}$, that is the child of $c^{(t)}$
not containing $v$. On the other hand, in the graph $G$ the vertex $v$ is
adjacent to a vertex $u$ if and only if the lowest common ancestor of $u$ and
$v$ in $T$ is a join node, by Definition~\ref{def_cograph}. The vertices whose
lowest common ancestor with $v$ is $c^{(t)}$ are exactly the leaves below
$s(t)$, and these sets are pairwise disjoint and cover $V(G)\setminus\{v\}$ as
$t$ ranges over the path. Hence
$d(v)=\sum_{t\,:\,c^{(t)}\ \text{join}} n_{s(t)}$, which
gives~\eqref{eq_bwdegree}. Since $d(v)$ does not refer to the cotree, neither
does $\bw(v)$.
\end{proof}

\begin{proof}[Proof of Proposition~\ref{prop_nodebalance}]
Write $\delta(c):=\dim\PWz_{\bw(c)}(G_c)$ and $s(c):=\vert S\cap V(G_c)\vert$ for
every node $c$ of $T$, so that~\eqref{eq_nodebalance} reads
$s(c)\in\{\delta(c),\delta(c)+1\}$.

\emph{Necessity and uniqueness of the labeling.} Let $S$ be a minimal uniqueness
set. By Theorem~\ref{theorem_cotree_characterization} we have $S=S(\tau)$ for some
admissible labeling $\tau$. Let $\tau$ be any such labeling. By the statement
proved in Appendix~\ref{appendix_cotree_characterization}, applied to the
restriction of $\tau$ to the subtree rooted at $c$, the set $S\cap V(G_c)$ is a
minimal uniqueness set of $\PWh_{\bw(c)}(G_c)$ if $\tau(c)=\tP$ and of
$\PWz_{\bw(c)}(G_c)$ if $\tau(c)=\tZ$. By Proposition~\ref{Pminor}
and~\eqref{eq_PWhat}, $s(c)=\delta(c)+1$ in the first case and $s(c)=\delta(c)$ in
the second. This proves~\eqref{eq_nodebalance}, and it also shows that $\tau$ is
determined by $S$ in the way stated.

\emph{Sufficiency.} Let $c$ be an internal node with children $c_1,c_2$. We first
note that
\begin{equation}\label{eq_deltarec}
\delta(c)=\delta(c_1)+\delta(c_2)+\gain(c).
\end{equation}
Indeed, apply Lemma~\ref{lemma_decomposition} to $G_c$ with bandwidth $\bw(c)$, so
that $\dim B_i=\delta(c_i)$ and $\dim A_i=\delta(c_i)+1$. If $\gain(c)=0$
then~\eqref{eq_dec_b} gives $\delta(c)=\dim B_1+\dim B_2$. If $\gain(c)=1$
then~\eqref{eq_dec_d} describes a subspace of the form~\eqref{eq_gluedsum}, and
Lemma~\ref{lemma_gluedsum} gives $\delta(c)=\dim A_1+\dim A_2-1$. Both cases agree
with~\eqref{eq_deltarec}. Since $\delta$ vanishes at the leaves, iterating
\eqref{eq_deltarec} shows that $\delta(c)$ is the sum of the gains of the internal
nodes of the subtree rooted at $c$.

Assume now that $\vert S\vert=\dim\PWh_\omega(G)$ and that~\eqref{eq_nodebalance}
holds at every node. Define $\tau(c):=\tP$ if $s(c)=\delta(c)+1$ and
$\tau(c):=\tZ$ if $s(c)=\delta(c)$, so that
$s(c)=\delta(c)+\mathbf{1}[\tau(c)=\tP]$ at every node. At the root,
$s(\mathrm{root})=\vert S\vert=\delta(\mathrm{root})+1$, hence
$\tau(\mathrm{root})=\tP$. At an internal node $c$ we have $s(c)=s(c_1)+s(c_2)$,
that is
\begin{multline*}
\delta(c)+\mathbf{1}[\tau(c)=\tP]\\
=\delta(c_1)+\delta(c_2)+\mathbf{1}[\tau(c_1)=\tP]+\mathbf{1}[\tau(c_2)=\tP],
\end{multline*}
and subtracting~\eqref{eq_deltarec} gives the balance
equation~\eqref{eq_tokenbalance}. Therefore $\tau$ is an admissible labeling. At a
leaf $v$ we have $\delta(v)=0$, so $\tau(v)=\tP$ if and only if $s(v)=1$, that is,
$v\in S$. Hence $S=S(\tau)$, and $S$ is a minimal uniqueness set by
Theorem~\ref{theorem_cotree_characterization}.
\end{proof}

\section{Proof of Theorem~\ref{theorem:mainreslt00}}\label{appendix_algorithm}
\begin{proof}
Correctness is immediate from
Theorem~\ref{theorem_cotree_characterization}: Algorithm~\ref{alg_coguniqsets}
computes $\bw$, $\crit$ and $\gain$ exactly as in
Definition~\ref{def_bookkeeping}, initializes $\tau(\mathrm{root})=\tP$, and at
every internal node assigns labels to the two children so that
$\mathbf{1}[\tau(c_1)=\tP]+\mathbf{1}[\tau(c_2)=\tP]=t=\mathbf{1}[\tau(c)=\tP]+\gain(c)$,
which is~\eqref{eq_tokenbalance}. The output is $S(\tau)$ for the labeling so
produced, hence a minimal uniqueness set. Conversely any admissible $\tau$ can
be produced by choosing $j$ appropriately at each node where $t=1$, so every
minimal uniqueness set is reachable.

For the cost, a full cotree of a cograph on $n$ vertices has $n$ leaves and
$n-1$ internal nodes. The bottom-up pass computing $n_c$ performs one addition
per internal node. The top-down pass performs, per internal node, at most two
subtractions, one comparison to evaluate $\gain$, and $O(1)$ assignments. The
final pass over the leaves is $O(n)$. The total is $O(n)$ arithmetic operations
of the stated kinds and $O(n)$ memory, and no eigenvalue, eigenvector or
distance is ever formed.
\end{proof}

\section{Proof of Theorem~\ref{theorem_usetscomplt}}
\label{appendix_theorem_usetscomplt}
\begin{proof}
Let $0=\lambda_1\leq\dots\leq\lambda_n$ be the Laplacian eigenvalues of $G$ with
orthogonal eigenvectors $\mathbf{1}_n=\boldsymbol{w}_1,\dots,\boldsymbol{w}_n$.
By Lemma~\ref{lemma_compltGLaplacian}, for $i\geq2$ the vector
$\boldsymbol{w}_i$ is an eigenvector of $\mathbf{L}_{G^{c}}$ with eigenvalue
$n-\lambda_i$, while $\mathbf{1}_n$ is associated with the eigenvalue $0$. Since
$0\leq\omega\leq n$ we have $0 \leq n-\omega$, so $\mathbf{1}_n$ is retained at
bandwidth $n-\omega$ and
$
\PW_{n-\omega}(G^{c})
=\spn\{\mathbf{1}_n\}\oplus\spn\{\boldsymbol{w}_i : i\geq2,\ n-\lambda_i\leq n-\omega\}.
$
The vectors $\boldsymbol{w}_i$ with $i\geq2$ are orthogonal to $\mathbf{1}_n$,
so intersecting with $\mathbf{1}_n^{\perp}$ removes exactly the first summand:
\begin{multline*}
\PWz_{n-\omega}(G^{c})
=\spn\{\boldsymbol{w}_i : i\geq2,\ n-\lambda_i\leq n-\omega\}
=\\
\spn\{\boldsymbol{w}_i : i\geq2,\ \lambda_i\geq\omega\},
\end{multline*}
which is $\CPW_{\omega}(G)$ by~\eqref{eq_defCPW}.

For the second identity apply the first one to the graph $G^{c}$, which also has
$n$ vertices, at bandwidth $n-\omega\in[0,n]$, and use $(G^{c})^{c}=G$:
$\PWz_{\,n-(n-\omega)}(G) = \CPW_{\,n-\omega}(G^{c})$, that is
$\PWz_{\omega}(G)=\CPW_{n-\omega}(G^{c})$. The statement on uniqueness sets is
immediate, since the two spaces are equal.
\end{proof}

\section{Proof of Theorem~\ref{theorem_multipartteuniq}}
\label{appendix_multipartteuniq}
\begin{proof}
Let $M$ have parts $V_1,\dots,V_q$ of sizes $n_1\leq\dots\leq n_q$ and
$n=\sum_i n_i$. Since $K_i^{c}$ is the empty graph on $n_i$ vertices, its
Laplacian is zero, and applying Lemma~\ref{Tjoin}(2) repeatedly to
$M=K_1^{c}\vee\dots\vee K_q^{c}$ gives the Laplacian spectrum of $M$: the
eigenvalue $0$ with eigenvector $\mathbf{1}_n$; for $i=1,\dots,q$, the eigenvalue
$n-n_i$, with the $(n_i-1)$-dimensional space of eigenvectors
\begin{equation}\label{eq_Wi}
W_i:=\{\boldsymbol{a}\in\R^{n} : \supp \boldsymbol{a}\subseteq V_i,\ \textstyle\sum_{v\in V_i}\boldsymbol{a}(v)=0\},
\end{equation}
where parts of equal size share the same eigenvalue, whose eigenspace is then the
direct sum of the corresponding spaces $W_i$; and the eigenvalue $n$ with multiplicity $q-1$, whose
eigenspace is spanned by the differences of the normalized indicators of the
parts. This accounts for $1+\sum_i(n_i-1)+(q-1)=n$ eigenvalues.

If $\omega\geq n$ then $\PW_\omega(M)=\R^{n}$ and $S=V(M)$ is the only minimal
uniqueness set, which is item~1.

Assume $\omega<n$. Then the eigenvalue $n$ is excluded, and $n-n_i\leq\omega$
holds exactly when $i\in R(\omega)$, so
\begin{equation}\label{eq_PWmultipartite}
\PW_\omega(M)=\spn\{\mathbf{1}_n\}\oplus\bigoplus_{i\in R(\omega)}W_i ,
\end{equation}
whence $\dim\PW_\omega(M)=1+\sum_{i\in R(\omega)}(n_i-1)$.

Let $S\subseteq V(M)$ and write $S_i:=S\cap V_i$. A general element of
$\PW_\omega(M)$ is $\boldsymbol{f}=c\mathbf{1}_n+\sum_{i\in R(\omega)}\boldsymbol{a}_i$
with $c\in\R$ and $\boldsymbol{a}_i\in W_i$, so that
$\boldsymbol{f}$ restricted to $V_i$ equals $c\mathbf{1}_{n_i}+\boldsymbol{a}_i$
for $i\in R(\omega)$ and $c\mathbf{1}_{n_j}$ for $j\notin R(\omega)$.

Suppose first that $\vert S_i\vert<n_i-1$ for some $i\in R(\omega)$. The
restriction map $W_i\to\R^{S_i}$ then has nontrivial kernel, since
$\dim W_i=n_i-1>\vert S_i\vert$, so there is a nonzero $\boldsymbol{a}_i\in W_i$
vanishing on $S_i$; it lies in $\PW_\omega(M)$ and vanishes on all of $S$, so $S$
is not a uniqueness set. Hence $\vert S_i\vert\geq n_i-1$ for all
$i\in R(\omega)$ is necessary, and together with $\vert S\vert=\dim\PW_\omega(M)$
this is the condition~\eqref{eq_multipartite_char}.

Conversely assume~\eqref{eq_multipartite_char} and let
$\boldsymbol{f}\in\PW_\omega(M)$ vanish on $S$. Counting,
$\vert S\vert = 1+\sum_{i\in R(\omega)}(n_i-1)$ while
$\sum_{i\in R(\omega)}\vert S_i\vert\geq\sum_{i\in R(\omega)}(n_i-1)$, so exactly
one of the following holds: either $\vert S_{i_0}\vert=n_{i_0}$ for exactly one
$i_0\in R(\omega)$ and $\vert S_i\vert=n_i-1$ for the remaining $i\in R(\omega)$,
with $S_j=\emptyset$ for $j\notin R(\omega)$; or $\vert S_i\vert=n_i-1$ for all
$i\in R(\omega)$ and $\vert S_{j_0}\vert=1$ for exactly one
$j_0\notin R(\omega)$.

In the second case, $\boldsymbol{f}$ vanishes at the vertex of $S_{j_0}$, where
it equals $c$, so $c=0$. In the first case, $\boldsymbol{f}$ vanishes on all of
$V_{i_0}$, so summing over $V_{i_0}$ and using
$\sum_{v\in V_{i_0}}\boldsymbol{a}_{i_0}(v)=0$ gives $c\,n_{i_0}=0$, so again
$c=0$. In either case $\boldsymbol{f}=\sum_{i\in R(\omega)}\boldsymbol{a}_i$ and,
for each $i\in R(\omega)$, $\boldsymbol{a}_i$ vanishes on $S_i$ with
$\vert S_i\vert\geq n_i-1$. If $\vert S_i\vert=n_i$ then $\boldsymbol{a}_i=0$
directly. If $\vert S_i\vert=n_i-1$, say $V_i\setminus S_i=\{p\}$, then
$\boldsymbol{a}_i$ vanishes off $p$ and sums to zero, so
$\boldsymbol{a}_i(p)=0$ as well. Hence $\boldsymbol{f}=\mathbf{0}_n$ and $S$ is a
uniqueness set; it is minimal because $\vert S\vert=\dim\PW_\omega(M)$.
\end{proof}

\begin{remark}
The proof also identifies the position of the ``spare'' sample: a minimal
uniqueness set omits one vertex from every part indexed by $R(\omega)$ except at
most one, and the remaining sample may be placed in any part, including a part
outside $R(\omega)$ all of whose vertices satisfy $\bw(v)<0$. This is the
concrete form taken by the token of Definition~\ref{def_admissible}.
\end{remark}

\section{Proof of Theorem~\ref{theorem:thrgrpsuniq}}
\label{appendix:proofthrgrpsuniq}

We first record the two structural facts stated in Section~\ref{sec_threshold},
together with a third one that takes care of ties.

\begin{lemma}\label{lemma_thresholdstructure}
Let $G$ be a threshold graph on $\{v_1,\dots,v_n\}$ generated by
$\{x_1,\dots,x_{n-1}\}$, and let $G_k$ be the subgraph induced on
$\{v_1,\dots,v_{k+1}\}$. Then:
\begin{enumerate}
\item $d_G(u)-d_{G_k}(u)$ is the same for every $u\in V(G_k)$; consequently the
      orderings of $V(G_k)$ by degree in $G$ and by degree in $G_k$ agree;
\item $v_{k+1}$ has minimum degree in $G_k$ if $x_k=0$ and maximum degree in
      $G_k$ if $x_k=1$;
\item if $d_G(u)=d_G(u')$ then there is an automorphism of $G$ exchanging $u$
      and $u'$.
\end{enumerate}
\end{lemma}
\begin{proof}
For $j>k$ with $x_j=1$, the vertex $v_{j+1}$ is joined to all of
$v_1,\dots,v_j\supseteq V(G_k)$, and for $x_j=0$ it is joined to none of them;
so every $u\in V(G_k)$ gains exactly $\#\{j>k : x_j=1\}$ neighbors outside
$G_k$, which proves item~1. Item~2 is the definition of the two operations:
$v_{k+1}$ is isolated in $G_k$ when $x_k=0$ and dominating when $x_k=1$.
For item~3, let $u\neq u'$ and suppose that
$N(u)\setminus\{u'\}\neq N(u')\setminus\{u\}$. Since $d_G(u)=d_G(u')$, these two
sets have the same number of elements, so there are vertices $x$ in the first but
not in the second and $y$ in the second but not in the first. Then $ux$ and $u'y$
are edges of $G$ while $uy$ and $u'x$ are not, so $\{u,u',x,y\}$ induces $2K_2$,
$P_4$ or $C_4$ according to whether none, exactly one or both of $uu'$ and $xy$
are edges. This contradicts Theorem~\ref{Tthreshold}(5). Hence the two sets are
equal, and the transposition of $u$ and $u'$ is an automorphism of $G$.
\end{proof}

\begin{proof}[Proof of Theorem~\ref{theorem:thrgrpsuniq}]
By Lemma~\ref{lemma_thresholdstructure}(3), vertices of equal degree are
interchangeable by an automorphism of $G$, and an automorphism maps minimal
uniqueness sets of $\PW_\omega(G)$ to minimal uniqueness sets. It therefore
suffices to exhibit one ordering of the vertices by nondecreasing degree for
which the conclusion holds; every other tie-breaking is obtained from it by such
an automorphism.

We prove the following statement by induction on $n$: for every threshold graph
$G$ on $n$ vertices and every $\omega\in\R$, there is an ordering of $V(G)$ by
nondecreasing degree whose first $\dim\PWh_{\omega}(G)$ vertices form a minimal
uniqueness set of $\PWh_{\omega}(G)$. Taking $\omega\geq0$ gives the theorem, since then
$\PWh_\omega(G)=\PW_\omega(G)$.

For $n=1$ the space $\PWh_\omega(G)$ is one-dimensional for every $\omega$ and
the single vertex is a minimal uniqueness set.

Let $n\geq2$ and let $G$ be generated by $\{x_1,\dots,x_{n-1}\}$, so that
$G=G'\ast\{v_n\}$ with $G':=G_{n-2}$ the threshold graph on $v_1,\dots,v_{n-1}$
and $\ast=\cup$ if $x_{n-1}=0$, $\ast=\vee$ if $x_{n-1}=1$. Apply
Lemma~\ref{lemma_decomposition} at the root, with $n_1=n-1$, $n_2=1$,
$A_1=\PWh_{\omega_1}(G')$ and $A_2=\PWh_{\omega_2}(\{v_n\})=\R$, and recall from
the base case of Appendix~\ref{appendix_cotree_characterization} that
$\PWz_{\omega_2}(\{v_n\})=\{0\}$.

\emph{Case $x_{n-1}=0$.} Here $\crit=0$ and $\omega_1=\omega_2=\omega$, and
$d_G(v_n)=0$, so $v_n$ has minimum degree in $G$ by
Lemma~\ref{lemma_thresholdstructure}(2), while by
Lemma~\ref{lemma_thresholdstructure}(1) the degree order on $V(G')$ is unchanged.
If $\omega\geq0$ then $\gain=1$ and, by
Proposition~\ref{prop_onestep}, $S$ is a minimal uniqueness set of
$\PWh_\omega(G)$ if and only if $S=S'\cup\{v_n\}$ with $S'$ a minimal uniqueness
set of $\PWh_{\omega}(G')$; also
$\dim\PWh_\omega(G)=\dim\PWh_\omega(G')+1$. Placing $v_n$
before the ordering of $V(G')$ provided by the induction hypothesis gives an
ordering of $V(G)$ by nondecreasing degree. Its first $\dim\PWh_\omega(G)$ vertices
are $v_n$ and the first $\dim\PWh_\omega(G')$ vertices of the ordering of $V(G')$,
which form a minimal uniqueness set of $\PWh_\omega(G')$; hence the claim.
If $\omega<0$ then $\gain=0$, $\dim\PWh_\omega(G)=1$, and by
Proposition~\ref{prop_onestep} the minimal uniqueness sets are the singletons
$\{v_n\}$ and $\{u\}$ with $\{u\}$ a minimal uniqueness set of
$\PWh_\omega(G')$; in particular $\{v_n\}$ works, and any ordering by
nondecreasing degree that starts with $v_n$ has the required property.

\emph{Case $x_{n-1}=1$.} Here $\crit=n$, $\omega_1=\omega-1$ and
$\omega_2=\omega-(n-1)$, and $d_G(v_n)=n-1$ is the maximum degree in $G$ by
Lemma~\ref{lemma_thresholdstructure}(2). Moreover
$d_{G'}(u)=d_G(u)-1$ for every $u\in V(G')$, so the degree order on $V(G')$ is
again unchanged.
If $\omega\geq n$ then $\gain=1$ and by Proposition~\ref{prop_onestep} both
children are labeled $\tP$, so $S=S'\cup\{v_n\}$ with $S'$ a minimal uniqueness
set of $\PWh_{\omega-1}(G')$; since $\omega-1\geq n-1$ this forces $S'=V(G')$
and $S=V(G)$, for which any ordering works.
If $\omega<n$ then $\gain=0$, and by Proposition~\ref{prop_onestep} either
$S=S'$ with $S'$ a minimal uniqueness set of $\PWh_{\omega-1}(G')$ and
$S\cap\{v_n\}=\emptyset$, or $S=S''\cup\{v_n\}$ with $S''$ a minimal uniqueness
set of $\PWz_{\omega-1}(G')$. We use the first alternative. It gives
$\dim\PWh_\omega(G)=\dim\PWh_{\omega-1}(G')$, and the induction hypothesis applied to $G'$ with
bandwidth $\omega-1$ provides an ordering of $V(G')$ by nondecreasing degree whose
first $\dim\PWh_{\omega-1}(G')$ vertices form a minimal uniqueness set of
$\PWh_{\omega-1}(G')$. Since the degree order on $V(G')$ agrees with that induced
from $G$, and $v_n$ has the largest degree in $G$, placing $v_n$ last gives an
ordering of $V(G)$ by nondecreasing degree with the same first
$\dim\PWh_\omega(G)$ vertices. This completes the induction.
\end{proof}

\end{document}